\documentclass[aps,prd,onecolumn,superscriptaddress,nofootinbib]{revtex4-2}

\usepackage{amsmath,amssymb}
\usepackage{graphicx}
\usepackage[colorlinks=true,linkcolor=blue,citecolor=blue,urlcolor=blue]{hyperref}

\begin{document}

\title{Kink formation on a spinning relativistic elastic loop}

\author{Nicholas B. Tufillaro}
\email{nick@aqualytics.eco}
\affiliation{Aqualytics, Corvallis, Oregon, USA}

\date{December 7, 2026}

\begin{abstract}
A closed loop of elastic string can spin as a rigid circle when its material moves around the circle at the speed of its transverse waves. Vortons, the current-carrying loops of cosmic string, are relativistic loops of this kind. Waves that bend such a loop out of its plane all turn at one speed, whatever their number of lobes. I show that a wave of finite height therefore forms sharp corners (kinks) in a finite time, for any equation of state. The time depends on the equation of state only through the transverse and longitudinal sound speeds, and it becomes infinite when the two speeds are equal. If the kinks dissipate energy, the height of the wave then decays as the inverse square root of time. A wave with kinks radiates gravitational waves with the power-law spectrum of a kink on a cosmic string, up to a cutoff fixed by its speed. Closed formulas for the energy and the radiated power of a wave agree with direct numerical solutions. On the nearly chiral stable vortons of the Carter--Peter model with a small mass ratio, the kinks take a long time to form.
\end{abstract}

\maketitle

\section{Introduction}\label{sec:introduction}

A loop of cosmic string that carries a current can be held open by the angular momentum of its charge carriers. Davis and Shellard called such stationary rotating loops vortons and studied their consequences for cosmology \cite{DS88,DS89}. Stable vortons can persist, and their abundance constrains the particle physics that makes strings superconducting \cite{BCDT96,CD00}. Recent estimates follow the loops of a string network as they radiate gravitational waves and settle into vortons \cite{PR13,ABPRS21}. Carter showed that, on scales large compared with its thickness, a superconducting string of the kind proposed by Witten \cite{Witten85} moves as an elastic string \cite{Carter89}. The energy per unit length and the tension of an elastic string depend on its local stretch, through a relation called the equation of state. Small perturbations travel along such a string at two speeds, transverse and longitudinal, both fixed by the equation of state \cite{Carter89b}. A circular loop is stationary when its material moves around it at the transverse speed \cite{CM93}. Simulations of such loops show shocks forming in the current and kinks forming in the shape \cite{MP99,CMP02}. In this paper I show that the waves that bend a spinning loop out of its plane form kinks in a finite time, for any equation of state whose two sound speeds differ, and I give the time and the number of the kinks.

Several equations of state are in use \cite{Peter92,CP95,Ringeval01}. Vilenkin and Carter found that a string with small-scale wiggles obeys an equation of state for which the two speeds are equal (the transonic string) \cite{Vilenkin90,Carter90,Carter95}. Carter showed that the equations of motion of the transonic string can be solved in closed form in flat space \cite{Carter90}. For Witten's strings Carter and Peter proposed a model with two mass scales, in which the transverse speed exceeds the longitudinal speed unless the current is strong and timelike \cite{CP95}. At the chiral state of this model, where the current is null, both speeds equal the speed of light, and the equations of motion can again be solved in closed form \cite{CP99,DKPS00,BOV01}. Carter and Martin first analyzed the stability of rotating circular loops \cite{CM93}. They showed that a circular vorton cannot be unstable to axisymmetric or rigid displacements. Higher in-plane modes become unstable only when the ratio of the longitudinal sound speed to the speed of rotation is small enough. Martin separated the perturbations of the ring into waves in its plane and waves out of it, for any equation of state \cite{Martin94}. He found the out-of-plane waves always stable, and he reduced the stability of the in-plane waves to the reality of the roots of a cubic that depends only on the two sound speeds. Martin and Peter found a finite range of states of Witten's bosonic model in which the vortons are stable \cite{MP95}. Nat\'ario, Queimada and Vicente studied rotating elastic loops for a family of equations of state, in flat space and around black holes \cite{NQV18}. In flat space they proved that a circular loop is linearly stable when it rotates more slowly than a threshold speed, which exceeds the longitudinal sound speed. They also gave an approximate formula for the threshold. Churilova, Kolo\v{s} and Stuchl\'{\i}k found that a circular loop around a Schwarzschild black hole is always unstable to perturbations in its plane, through its first radial mode \cite{CS23}. Churilova and Stuchl\'{\i}k obtained the regions of stability of rotating loops in the Kerr spacetime \cite{CS25}. Current-carrying loops have also been followed in axisymmetric motion around rotating black holes \cite{JS09,KS13}.

Vortons have also been studied in field theory \cite{RV08} and followed numerically, both in field theory and in the elastic description. Lemperiere and Shellard simulated a version of Witten's bosonic model in three dimensions and found that large vortons started from an elliptical shape survive for long times \cite{LS03}. They also gave an analytic criterion for the instability of the current \cite{LS03b}. Battye and Sutcliffe constructed vortons of a global version of the theory. Their vortons were stable to axially symmetric perturbations and unstable to others \cite{BS09}. Garaud, Radu and Volkov found stable vortons as stationary solutions of the field equations \cite{GRV13}. Battye and Cotterill constructed vortons of the gauged theory and found no instability to axial or non-axial perturbations. They also found that the radii and oscillation frequencies of their vortons agree with the elastic description \cite{BC21}. With Pearson they measured the frequencies and growth rates of the modes of such vortons \cite{BCP22}. Battye and Cotterill also studied longitudinal (pinching) instabilities of superconducting strings \cite{BC23}, and Harigaya et al.\ found in lattice simulations that global superconducting strings relax to vortons by emitting Nambu--Goldstone radiation \cite{HNXY25}. In the elastic description, Martin and Peter followed the motion of planar loops of the Carter--Peter model \cite{MP99}. They found that discontinuities (shocks) form in the current when it is spacelike, and sharp corners (kinks) form in the shape when it is timelike. They reported no shocks for the transonic model, whose circular loops are stable. Cordero-Cid, Martin and Peter extended these simulations to three dimensions \cite{CMP02}. They found that a perturbation out of the plane, which is stable in the linear theory, is coupled to the longitudinal mode by nonlinear effects. It then produces twice as many shock fronts or kinks as it has lobes. They gave no theory of the coupling.

The analytic work on finite waves has concerned mainly the current. Vlasov showed that longitudinal waves on a current-carrying string steepen into shocks \cite{Vlasov99}. He remarked that transverse waves might steepen as well, and he suggested extending the study to rotating loops. Trojan and Vlasov studied how the current changes across a shock and whether shocks survive perturbations of the worldsheet \cite{TV12,TV11}. Trojan found moving kinks as exact solutions of the string equations \cite{Trojan14}. He also noted that the formation of kinks had been seen only in simulations, with no analytic formula to explain it \cite{Trojan13}. The present paper gives that theory for the out-of-plane waves of a spinning loop.

A loop that oscillates radiates. For Nambu--Goto loops, whose oscillations reach the speed of light, Vachaspati and Vilenkin found the gravitational power to be $\Gamma G\mu^{2}c$, with $\Gamma$ of order 50 to 100 \cite{VV85,VS00,DV05}. Here $\mu$ is the mass per unit length of the string. Cusps and kinks dominate the gravitational emission at high frequency and produce bursts of gravitational waves \cite{DV00,DV01}, for which the LIGO--Virgo--KAGRA detectors search \cite{LVK21}. Vilenkin and Vachaspati showed that an oscillating loop of superconducting string radiates most of its electromagnetic power from its cusps, in short beamed bursts \cite{VV87,SPG87}. Loops with kinks and no cusps radiate at the same order, and superconducting loops of this kind emit fan-shaped beams \cite{GV87}. Rybak and Sousa showed that a current suppresses the gravitational emission of cusps, of kinks and of several families of loops of the transonic model \cite{RS22}. Babichev and Dokuchaev computed the gravitational and electromagnetic power of small oscillations of chiral loops close to the vorton state, and the time in which radiation damps them \cite{BD02,BD03}. Here I give the power and the damping time of a small out-of-plane wave for any equation of state and any speed of rotation below the speed of light.

The work grew out of a study of the Newtonian problem, a free loop of Hookean string \cite{T26}. In that loop the out-of-plane waves of a spinning ring turn at twice its rotation rate and support periodic orbits that I called ``flappers.'' A string moving along itself at the speed of its transverse waves keeps any shape \cite{Routh,HP90}. Healey proved that the spinning circle of a stiff elastic string is stable \cite{Healey90}, and Hanna found the shapes of a string that rotates rigidly with no flow of material along it \cite{Hanna13}. The method throughout is a reduced Lagrangian for rotating waves, shapes that turn rigidly about the axis while the material slides through them. Every linear mode of the ring is such a wave. The reduced Lagrangian therefore recovers the linear spectrum and gives the radiation of a small wave and the first nonlinear corrections. Most of the numerical work uses the equation of state of Nat\'ario et al., whose longitudinal sound speed is constant. I also test the main formulas on a relativistic Hookean string and on the Carter--Peter model, and I check each result against a direct numerical solution of the string equations.

The main results are these. Out-of-plane waves with any number of lobes around the loop turn at one laboratory speed, the relativistic sum of the rotation speed with itself, as the frequencies of Carter and Martin imply \cite{CM93,Martin94}. A wave of finite height therefore drives its own harmonics in resonance. Its slope obeys a conservation law with a cubic flux, which I call the slope law. A smooth wave with $m$ lobes forms $2m$ kinks after a time inversely proportional to the square of its height. The rate of steepening is proportional to the difference of the squares of the two sound speeds, and it vanishes for the transonic string. Measured in periods of the wave, the time to form kinks depends on the equation of state only through the two speeds. The energy of a small wave and its gravitational and electromagnetic power follow in closed form, the powers as single integrals of Bessel functions. Unless its height is very small, a wave forms kinks before gravitational radiation damps it. After the kinks form, a zigzag (triangle) wave turns rigidly at every height. A smooth wave on a string with a small dissipation instead follows the entropy solution of the slope law, the solution selected by a vanishing viscosity, and decays. Its gravitational radiation follows the power law of index $-5/3$ known for kinks on cosmic strings, up to a cutoff that depends on the speed of the wave. For the Carter--Peter model the kinks form slowly near the chiral state. A direct integration of a vorton of this model shows the kinks forming where the slope law predicts. The slope law also accounts for the number of shock fronts and kinks seen by Cordero-Cid et al.

This paper is organized as follows. Section~\ref{sec:model-rotating-waves} states the model and the reduced Lagrangian. Section~\ref{sec:linear-spectrum-spinning} rederives the linear spectrum of the ring in the variables used later and gives the threshold of instability for the equation of state of Nat\'ario et al. Section~\ref{sec:radiation-small-out} computes the radiation and the energy of a small out-of-plane wave. Section~\ref{sec:weakly-nonlinear-theory} derives the slope law and the dependence of the turning rate on the height of the wave. Section~\ref{sec:waves-kinks} follows the wave after its kinks form and gives its radiation. Section~\ref{sec:newtonian-limit} gives the Newtonian limit for a general tension law, Sec.~\ref{sec:vorton-model} applies the results to the Carter--Peter model, and Sec.~\ref{sec:discussion} discusses them. The appendixes describe the numerical method and the derivations.

\section{Model and rotating waves}\label{sec:model-rotating-waves}

\subsection{The elastic string}\label{sec:elastic-string}

The worldsheet of the string is $X^{\mu}(t, \lambda)$, with $t$ the time of an inertial frame and $\lambda \in [0, 2\pi)$ a label attached to the material. I use units in which the speed of light is 1 and the natural (unstretched) length of the loop is $2\pi$. The natural radius of the loop is then $R_{0} = 1$, and $\lambda$ measures natural length. I restore the speed of light $c$ in the final formulas for powers and times. The metric induced on the worldsheet is $h_{AB} = \eta_{\mu \nu} \partial_{A} X^{\mu} \partial_{B} X^{\nu}$, with $\eta_{\mu\nu}$ the Minkowski metric and the indices $A$ and $B$ running over $t$ and $\lambda$. I write $h$ for its determinant, as Natário et al. do \cite{NQV18}. With $\mathbf{a} = \partial_{\lambda} \mathbf{X}$ and $\mathbf{v} = \partial_{t} \mathbf{X}$,
\begin{equation}
-h = |\mathbf{a}|^{2} (1 - |\mathbf{v}|^{2}) + (\mathbf{a} \cdot \mathbf{v})^{2} . \label{eq:D}
\end{equation}
The proper number density of the material, the inverse of the proper length per unit label, is $n$, with $n^{2} = (1 - |\mathbf{v}|^{2})/(-h)$. The Lagrangian density of an elastic string is \cite{Carter89,NQV18}
\begin{equation}
\mathcal{L} = -\rho(n) \sqrt{-h} , \label{eq:L}
\end{equation}
where the function $\rho(n)$, the rest energy per unit proper length, is the equation of state. The pressure is $p = n \, \mathrm{d}\rho/\mathrm{d}n - \rho$, and the tension is $-p$. Small perturbations travel relative to the material at the transverse speed $c_{T}$ and the longitudinal speed $c_{L}$ \cite{Carter89b}, with
\begin{equation}
c_{T}^{2} = -\frac{p}{\rho} , \qquad c_{L}^{2} = \frac{\mathrm{d}p}{\mathrm{d}\rho} . \label{eq:speeds}
\end{equation}
Natário et al. write $s$ and $c$ for these speeds. In the notation of Carter \cite{Carter89}, $\rho$ is the energy per unit length $U$, $-p$ is the tension $T$, and $n$ is the density $\nu$ of the conserved current that is timelike. The formulas of this paper hold for any equation of state. They contain it only through the values of $\rho$, $n$, $c_{T}$ and $c_{L}$ on the spinning ring.

For the numerical work I use the law that Natário et al. call non-prestressed,
\begin{equation}
\rho(n) = \frac{c_{L}^{2} + n^{1 + c_{L}^{2}}}{1 + c_{L}^{2}} , \label{eq:law}
\end{equation}
for which $p = c_{L}^{2} (\rho - 1)$ and $c_{L}$ is the same at every stretch. This string is unstressed at $n = 1$, where $\rho = 1$, and a stretched string ($n < 1$) is under tension. It is the rigid string at $c_{L} = 1$ and dust at $c_{L} = 0$. Energies per unit length are in units of $\mu c^{2}$, with $\mu$ the rest mass per unit length of the unstretched string. Unless stated otherwise, the numbers below are for the law (\ref{eq:law}) with $c_{L} = 0.5$.

\subsection{The spinning ring}\label{sec:spinning-ring}

A circle of radius $R$ whose material moves around it at the speed $u$ is an equilibrium when $u = c_{T}$, that is, when the material moves at the transverse sound speed \cite{CM93,NQV18}. Natário et al. write $v$ for this speed. Routh showed that a chain moving along itself keeps any shape when its speed is that of its transverse waves \cite{Routh}, and the condition $u = c_{T}$ is the relativistic form of his result. The radius of the ring is $R = \sqrt{1 - u^{2}}/n$, as Natário et al. found. For the law (\ref{eq:law}) the ring of speed $u$ has
\begin{equation}
\rho = \frac{c_{L}^{2}}{c_{L}^{2} + u^{2}} , \qquad n^{1 + c_{L}^{2}} = \frac{c_{L}^{2} (1 - u^{2})}{c_{L}^{2} + u^{2}} . \label{eq:ring}
\end{equation}
A faster ring is therefore more stretched and has a lower rest energy per unit proper length. Below, $u$ always denotes the speed of the ring, which is also its transverse sound speed, and $c_{L}$ denotes the longitudinal speed at the stretch of the ring. In the laboratory the ring is a string moving along itself at the speed $u$. Its energy per unit length is $\rho (1 + u^{2})$, its momentum per unit length is $\rho u$, and it has no stress in its plane. I checked the three values against the stress-energy tensor of the numerical model to $10^{-12}$.

\subsection{Reduced Lagrangian of rotating waves}\label{sec:reduced-lagrangian-rotating}

A rotating wave is a motion of the form
\begin{equation}
\mathbf{X}(t, \lambda) = \mathsf{R}_{z}(W t) \, \mathbf{Y}(\lambda + s t) , \label{eq:rw}
\end{equation}
in which $\mathsf{R}_{z}(W t)$ is the rotation by the angle $W t$ about the $z$ axis. The shape $\mathbf{Y}$ turns about the axis at the angular velocity $W$, while the material slides through it at the rate $s$ in label. I write $\mathbf{Y} = (r \cos \phi, r \sin \phi, z)$, with $r$, $\phi$ and $z$ functions of $\lambda$, and denote derivatives with respect to $\lambda$ by primes. The velocity is $\mathbf{v} = W \hat{\mathbf{z}} \times \mathbf{Y} + s \mathbf{Y}'$, and Eq.~(\ref{eq:D}) becomes
\begin{equation}
-h = \Pi (1 - W^{2} r^{2}) + r^{2} \phi'^{2} , \qquad \Pi = r'^{2} + z'^{2} , \label{eq:Drw}
\end{equation}
with $|\mathbf{v}|^{2} = s^{2} (\Pi + r^{2} \phi'^{2}) + 2 s W r^{2} \phi' + W^{2} r^{2}$. The Lagrangian density (\ref{eq:L}) then depends only on $r$, $\phi'$, $\Pi$, $W$ and $s$, and I write it as $\mathcal{L}(r, \phi', \Pi, W, s)$. Rotating waves are the critical points of $\int \mathcal{L} \, \mathrm{d}\lambda$ at fixed $W$ and $s$, and their angular momentum about the axis is $L_{z} = \int \partial \mathcal{L}/\partial W \, \mathrm{d}\lambda$. The height $z$ enters only through $\Pi$, and the equation for $z$ is
\begin{equation}
\frac{\mathrm{d}}{\mathrm{d}\lambda} \left( \frac{\partial \mathcal{L}}{\partial \Pi} \, z' \right) = 0 . \label{eq:zeq}
\end{equation}
Along a rotating wave the product of $\partial \mathcal{L}/\partial \Pi$ and the slope $z'$ is constant. Every single linear mode of the ring is a rotating wave, and the derivatives of $\mathcal{L}$ at the ring ($r = R$, $\phi' = 1$, $\Pi = 0$) give the linear spectrum. Higher derivatives give the nonlinear corrections of Sec.~\ref{sec:weakly-nonlinear-theory}. Only the first two derivatives of $\rho(n)$ at the ring enter the results below, and Eq.~(\ref{eq:speeds}) fixes them in terms of $u$ and $c_{L}$. I carried out the derivations symbolically and checked each formula against the numerical model of Appendix~\ref{app:numerical-method}.

\section{Linear spectrum of the spinning ring}\label{sec:linear-spectrum-spinning}

\subsection{Out-of-plane waves}\label{sec:out-plane-waves}

Let a pattern turn at the rim speed $V = WR$ while the material moves at $u$, which makes $s = (u - V)/R$. On the ring,
\begin{equation}
\frac{\partial \mathcal{L}}{\partial \Pi} = \frac{n \rho \, V \, [(1 + u^{2}) V - 2u]}{2 \sqrt{1 - u^{2}}} . \label{eq:LP}
\end{equation}
By Eq.~(\ref{eq:zeq}), a small out-of-plane wave of any shape is a rotating wave when $\partial \mathcal{L}/\partial \Pi = 0$. The derivative vanishes at $V = 0$, a shape frozen in the laboratory through which the material slides, and at
\begin{equation}
V = w \equiv \frac{2u}{1 + u^{2}} , \label{eq:w}
\end{equation}
the relativistic sum of the speed $u$ with itself. Carter and Martin found these two modes for any equation of state, one at rest and one turning at the speed $w$ \cite{CM93,Martin94}. Neither condition depends on the shape, and the out-of-plane waves therefore have no dispersion. A wave with $m$ lobes around the loop flaps at the frequency $m w/R$ in the laboratory. I call $m w/R$ the flap frequency and $2\pi R/(m w)$ the flap period. A bend released from rest splits into a frozen part, a fraction $(1 - u^{2})/2$ of its height, and a turning part, a fraction $(1 + u^{2})/2$. Natário et al. gave the characteristic polynomial of the out-of-plane (polar) modes \cite{NQV18}. For the mode with $j$ lobes its roots are, in magnitude, $j u/R$ and $j u (1 - u^{2})/[R (1 + u^{2})]$. They are the frequencies of the frozen and the turning shapes seen from the moving material. Lamb and Southwell found the same pair of waves on a thin disk spinning about its axis, held taut by its own centrifugal tension \cite{LS21}. Its mode with one nodal diameter gives two waves in the laboratory, one that turns at twice the angular velocity of the disk and one that is fixed in space, a slight tilt of the disk. On the disk only that mode has a partner fixed in space. On the elastic ring every lobe number has one, because the material moves at the speed of its transverse waves. Mour\~ao, Nat\'ario and Vicente have studied a rigidly rotating relativistic elastic disk \cite{MNV25}.

\subsection{In-plane waves and the threshold of instability}\label{sec:in-plane-waves}

\begin{figure}
\centering
\includegraphics[width=0.6\columnwidth]{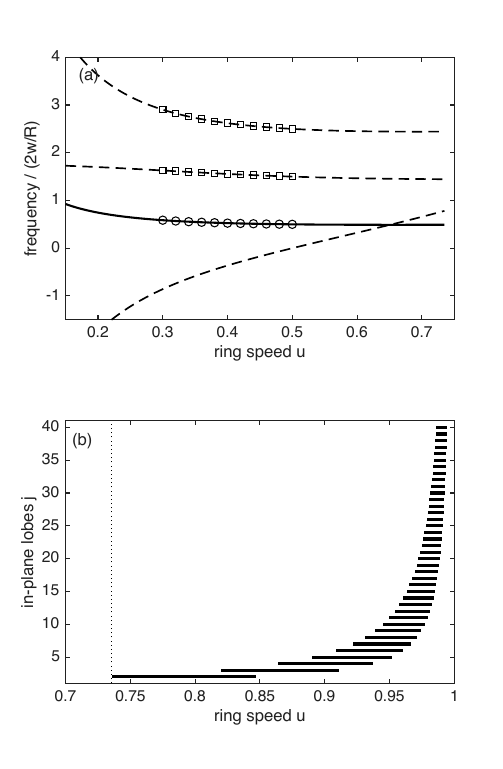}
\caption{Linear spectrum of the spinning ring for $c_{L} = 0.5$. (a) Frequencies of the breathing mode (solid line) and of the three four-lobe in-plane modes (dashed lines), in units of the flap frequency $2w/R$ of a two-lobe wave. Circles and squares are measured in numerical runs. (b) Windows of instability for in-plane lobe numbers $j = 2$ to 40 (bars). The dotted line is the approximate threshold of Natário et al. \cite{NQV18}.}
\label{fig:spectrum}
\end{figure}

For in-plane waves the shape enters through $r$ and $\phi'$, and $\Pi = r'^{2}$. A wave with $j$ lobes and a small radial amplitude is a rotating wave when the $2 \times 2$ Hessian of $\mathcal{L}$ in $r$ and $\phi'$, with $2 j^{2} \partial \mathcal{L}/\partial \Pi$ added to its $rr$ element, is singular. Apart from the frozen shapes ($V = 0$), this condition gives a cubic in the rim speed,
\begin{equation}
\begin{split}
& j^{2} (1 + u^{2})(c_{L}^{2} u^{2} - 1) \, V^{3} + 2 j^{2} u \, [2 + u^{2} - c_{L}^{2} (1 + 2u^{2})] \, V^{2} \\
& \quad + \{ j^{2} [c_{L}^{2} (1 + 5u^{2}) - u^{2} (5 + u^{2})] + c_{L}^{2} (1 - 3u^{2}) + u^{2} (3 - u^{2}) \} \, V + 2u (j^{2} - 1)(u^{2} - c_{L}^{2}) = 0 ,
\end{split} \label{eq:cubic}
\end{equation}
whose roots give the laboratory frequencies $j V/R$. Martin obtained this cubic for any equation of state \cite{Martin94}. His Eq.~(24), multiplied by $-u/j$, becomes Eq.~(\ref{eq:cubic}) when his frequency $\sigma$ is set to $jV/u$. The breathing mode ($j = 0$) has the frequency $\omega_{b}$, with
\begin{equation}
(\omega_{b} R)^{2} = \frac{c_{L}^{2} (1 - 3u^{2}) + u^{2} (3 - u^{2})}{(1 + u^{2})(1 - c_{L}^{2} u^{2})} . \label{eq:breath}
\end{equation}
Equations~(\ref{eq:cubic}) and (\ref{eq:breath}) hold for any equation of state. Carter and Martin derived a stability criterion of this generality for the modes of the circular loop \cite{CM93}, and Martin reduced it to the reality of the roots of the cubic \cite{Martin94}. At $u = c_{L}$, where the two speeds are equal, the cubic factors, and its roots are $V = 0$ and $V = (j \pm 1) w/j$. Figure~\ref{fig:spectrum}(a) compares Eqs.~(\ref{eq:cubic}) and (\ref{eq:breath}) with the frequencies of the breathing and four-lobe modes measured in numerical runs. The formulas and the measurements agree to three or four digits.

The ring is unstable where the cubic has complex roots. Martin mapped these regions in the plane of $c_{L}^{2}$ and $c_{T}^{2}$ and showed that the ring is stable whenever $c_{L} > c_{T}$ \cite{Martin94}. Here I follow the roots along the family of rings of the law (\ref{eq:law}). For $c_{L} = 0.5$ the first window of instability belongs to the in-plane oval ($j = 2$) and runs from $u = 0.73611$ to $0.84730$. The windows of higher lobe numbers start at higher speeds and overlap (Fig.~\ref{fig:spectrum}(b)). For $j = 2$ to 400 they leave no gap, and the ring is unstable at every speed from $0.73611$ to at least $0.999$. The oval as the first unstable mode agrees with the conclusion of Carter and Martin that the circular loop can be unstable only in modes with $j \geq 2$ \cite{CM93,Martin94}. The threshold agrees with the approximate formula of Natário et al., which gives $0.73507$. The growth per rotation predicted by the cubic, $1.3702$ at $u = 0.74$, equals the largest Floquet multiplier of the numerical ring.

\section{Radiation of a small out-of-plane wave}\label{sec:radiation-small-out}

\subsection{Gravitational and electromagnetic power}\label{sec:gravitational-electromagnetic-power}

The frozen part of a wave and the ring itself are stationary in the laboratory and do not radiate. A turning wave $z = A \cos m(\phi - w t/R)$, with $\phi$ the laboratory azimuth, radiates at the flap frequency $\omega = m w/R$. To first order in $A$, its stress-energy per unit label differs from that of the ring by a momentum density $\delta \mathcal{T}^{0z} = -\rho u \, \partial z/\partial \lambda$ and a flux $\delta \mathcal{T}^{\phi z} = w \, \delta \mathcal{T}^{0z}$ (Appendix~\ref{app:radiation-formulas}). The other components follow from these by symmetry. I used the formula of Weinberg for the power of a periodic source in linearized gravity, which holds for sources moving at any speed \cite{Weinberg72}. Integration of the source around the ring turns the phase factors into Bessel functions $J_{m}$ of the argument $\sigma = m w \sin \Theta$, where $\Theta$ is the angle from the spin axis. With $G$ the gravitational constant, the power per unit solid angle is
\begin{equation}
\frac{\mathrm{d}P_{g}}{\mathrm{d}\Omega} = 2\pi G \rho^{2} u^{2} m^{2} \omega^{2} A^{2} \left[ \cos^{2}\Theta \, J_{m}(\sigma)^{2} + w^{2} \sin^{2}\Theta \, J_{m}'(\sigma)^{2} \right] , \label{eq:dPg}
\end{equation}
and the total power is $P_{g} = \Gamma_{g} \, G \mu^{2} c \, (A/R)^{2}$, with $\rho$ in units of $\mu$ and
\begin{equation}
\Gamma_{g} = 4\pi^{2} \rho^{2} u^{2} w^{2} m^{4} \, \mathcal{I}_{g} , \qquad \mathcal{I}_{g} = \int_{0}^{\pi} \left[ \cos^{2}\Theta \, J_{m}(\sigma)^{2} + w^{2} \sin^{2}\Theta \, J_{m}'(\sigma)^{2} \right] \sin\Theta \, \mathrm{d}\Theta . \label{eq:Gg}
\end{equation}
The ratio $\Gamma_{g}/\rho^{2}$ depends on $u$ and $m$ alone. Appendix~\ref{app:radiation-formulas} gives the derivation.

The electromagnetic power depends on the charge and the current carried by the ring. Let the ring carry, in the laboratory, a charge $\Lambda_{e}$ per unit length and a current $I_{e}$. To first order in $A$ the wave tilts this line of charge and current and carries its pattern around at the speed $w$. The conservation of charge then fixes the source (Appendix~\ref{app:radiation-formulas}). The integration in Maxwell's theory \cite{Jackson99} gives, in Gaussian units with $c = 1$,
\begin{equation}
P_{e} = \pi^{2} m^{4} w^{2} \left( \frac{A}{R} \right)^{2} \int_{0}^{\pi} \left[ w^{2} I_{e}^{2} \cos^{2}\Theta \, J_{m}'(\sigma)^{2} + (I_{e} - \Lambda_{e} w \sin^{2}\Theta)^{2} \, \frac{J_{m}(\sigma)^{2}}{\sin^{2}\Theta} \right] \sin\Theta \, \mathrm{d}\Theta . \label{eq:Pe}
\end{equation}
For a charge $\Lambda_{0}$ per unit natural length carried with the material, $\Lambda_{e} = \Lambda_{0} R_{0}/R$ and $I_{e} = \Lambda_{e} u$. Then $P_{e} = \Gamma_{e} \Lambda_{0}^{2} c \, (A/R)^{2}$, with
\begin{equation}
\Gamma_{e} = \pi^{2} m^{4} w^{2} \frac{R_{0}^{2}}{R^{2}} \int_{0}^{\pi} \left[ u^{2} w^{2} \cos^{2}\Theta \, J_{m}'(\sigma)^{2} + (u - w \sin^{2}\Theta)^{2} \, \frac{J_{m}(\sigma)^{2}}{\sin^{2}\Theta} \right] \sin\Theta \, \mathrm{d}\Theta . \label{eq:Ge}
\end{equation}
In the string models of vortons, a charge carried with the material is the case of a timelike current (the electric regime), in which the material is the fluid of charge carriers. For a spacelike current (the magnetic regime) the material carries a current and no charge in its own rest frame, and $I_{e} = \Lambda_{e}/u$. Equation~(\ref{eq:Pe}) covers both cases. I neglect the effect of the electromagnetic field on the equation of state. Because the frozen part of a wave enters none of these formulas, the power of a bend released from rest is that of its turning part, a fraction $(1 + u^{2})/2$ of its height.

\subsection{Energy of the wave and radiative damping}\label{sec:energy-wave-radiative}

A turning wave has an energy and an angular momentum of its own. Its part of the reduced Lagrangian is $\int (\partial \mathcal{L}/\partial \Pi) \, z'^{2} \, \mathrm{d}\lambda$. By the averaged-Lagrangian method of Whitham \cite{Whitham74}, the derivative of this part with respect to $W$, at fixed rotation of the material, is the angular momentum $L_{\mathrm{wave}}$ of the wave. Its energy is $E_{\mathrm{wave}} = (w/R) L_{\mathrm{wave}}$. The derivative of $\partial \mathcal{L}/\partial \Pi$ with respect to $W$ at fixed rotation of the material is $\rho u$ (Sec.~\ref{sec:slope-law}), and
\begin{equation}
L_{\mathrm{wave}} = \pi \rho u \, m^{2} A^{2} , \qquad E_{\mathrm{wave}} = \frac{\pi \rho \, u w \, m^{2} A^{2}}{R} . \label{eq:Ew}
\end{equation}
The energy and the angular momentum of the rings change in the ratio $u/R$ along their family. A ring that gives up the angular momentum $L_{\mathrm{wave}}$ loses the energy $(u/R) L_{\mathrm{wave}}$. A loop that carries a wave then lies $E_{\mathrm{wave}} (1 - u/w) = E_{\mathrm{wave}} (1 - u^{2})/2$ above the ring of equal angular momentum. The energies of computed rotating waves of height $0.01R$ agree with this value to within $7 \times 10^{-4}$ for $m = 2$ and 3 and $u = 0.2$ to 0.7.

Radiation from a pattern that turns rigidly at the angular velocity $w/R$ carries away energy and angular momentum in the ratio $w/R$, which is also the ratio $E_{\mathrm{wave}}/L_{\mathrm{wave}}$. In the numerical model the phase of the radiated amplitudes winds $m$ times around the spin axis, as this ratio requires. The wave thus loses its energy at the rate $P_{g}$ and its angular momentum at the rate $P_{g} R/w$. With $\rho$ in units of $\mu$, the damping time of the wave is
\begin{equation}
t_{\mathrm{rad}} = \frac{E_{\mathrm{wave}}}{P_{g}} = \frac{R}{c} \, \frac{c^{2}}{G\mu} \, \frac{1}{4\pi \rho \, u w \, m^{2} \, \mathcal{I}_{g}} , \label{eq:trad}
\end{equation}
which does not depend on the height of the wave. Babichev and Dokuchaev found the same independence for small oscillations of chiral loops \cite{BD02,BD03}.

\subsection{Values and checks}\label{sec:values-checks}

\begin{figure}
\centering
\includegraphics[width=0.6\columnwidth]{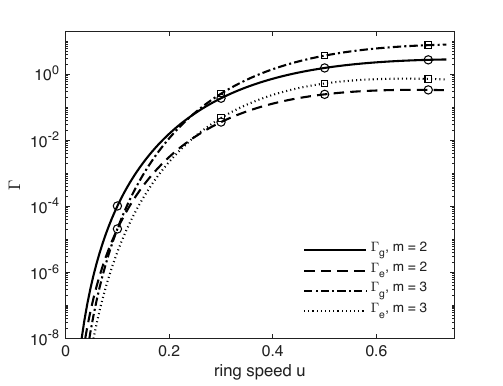}
\caption{Radiated power of a turning out-of-plane wave, $P_{g} = \Gamma_{g} G \mu^{2} c (A/R)^{2}$ and $P_{e} = \Gamma_{e} \Lambda_{0}^{2} c (A/R)^{2}$, for $c_{L} = 0.5$. Lines are Eqs.~(\ref{eq:Gg}) and (\ref{eq:Ge}). Circles ($m = 2$) and squares ($m = 3$) are computed from the stress-energy tensor of the numerical model for waves of height $0.005R$.}
\label{fig:power}
\end{figure}

Figure~\ref{fig:power} shows $\Gamma_{g}$ and $\Gamma_{e}$ for two- and three-lobe waves. For $m = 2$, $\Gamma_{g} = 0.188$, $1.55$ and $2.73$ at $u = 0.3$, $0.5$ and $0.7$, and $\Gamma_{e} = 0.0357$, $0.246$ and $0.335$. For $m = 3$, $\Gamma_{g} = 0.257$, $3.66$ and $7.59$. At low speed both powers fall as $u^{2m + 4}$, as for a multipole of order $m + 1$. For $m = 2$, $\Gamma_{g} \to (2^{17} \pi^{2}/105) u^{8} \approx 12\,300 \, u^{8}$ and $\Gamma_{e} \to (26\,624 \pi^{2}/105) u^{8} \approx 2500 \, u^{8}$. The values of $\Gamma_{g}$ are small compared with $\Gamma \approx 50$ for Nambu--Goto loops \cite{VS00,DV05}, because the wave moves well below the speed of light and its height is a small fraction of the radius. The power at the flap frequency is proportional to the square of the height at every speed. The power at twice the flap frequency is of fourth order in the height. For periodic orbits of heights $0.025R$ to $0.2R$ at $u = 0.5$, the fitted exponents are 1.97 and 4.00.

I computed the power independently by sampling the stress-energy tensor of the numerical model over one period. I then evaluated Weinberg's formula and its Maxwell counterpart on a grid of directions (Appendix~\ref{app:numerical-method}). For waves of height $0.005R$ the two calculations agree to $3 \times 10^{-4}$ for $m = 2$ and 3 and $u = 0.1$ to $0.7$. The code reproduces Larmor's formula for a slowly moving charge on a circle to $4 \times 10^{-5}$. It also reproduces the total synchrotron power of a charge on a circle to $4 \times 10^{-5}$ at speeds of 0.5 and 0.8. Two masses on a rotating rod form a source whose stress-energy is conserved. For this source the computed power exceeds the quadrupole formula by 0.24 times the square of the orbital speed, for speeds up to 0.1. Weinberg's form of the power and the transverse-traceless projection of the spatial stress agree to $10^{-8}$ on the string. I also found larger waves as periodic orbits of the full equations. For these waves the power divided by the square of the measured turning height agrees with Eq.~(\ref{eq:Gg}) to within 1.5\% at $u = 0.5$ and 0.7, for heights up to $0.1R$. At $u = 0.3$, where the first-order power is small, the difference grows with height, to 4\% for $m = 2$ and 13\% for $m = 3$ at $0.1R$. To test Eq.~(\ref{eq:Pe}), I gave the numerical string a current along itself in addition to the charge carried with the material. I tested five combinations of the two, among them the current that is purely spatial in the frame of the material ($I_{e} = \Lambda_{e}/u$). The computed power agrees with Eq.~(\ref{eq:Pe}) to within $6 \times 10^{-5}$ at $u = 0.3$, 0.5 and 0.7.

\begin{figure}
\centering
\includegraphics[width=0.6\columnwidth]{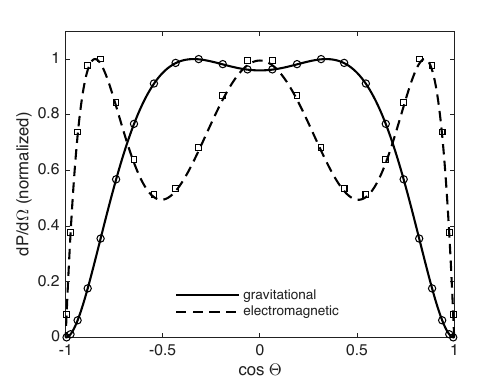}
\caption{Angular distribution of the power of a two-lobe turning wave at the flap frequency, for $u = 0.5$ and $c_{L} = 0.5$, normalized to its maximum, against the cosine of the angle $\Theta$ from the spin axis. Lines are Eq.~(\ref{eq:dPg}) and its electromagnetic counterpart for a charge carried with the material. Circles (gravitational) and squares (electromagnetic) are from the numerical stress-energy tensor, averaged over azimuth.}
\label{fig:pattern}
\end{figure}

Figure~\ref{fig:pattern} shows the angular distribution of the power at the flap frequency for $m = 2$ and $u = 0.5$. Both distributions vanish on the spin axis. The gravitational power is broad. It has its maximum at $|\cos\Theta| = 0.34$, and in the plane it is 0.96 of the maximum. The electromagnetic power peaks at $|\cos\Theta| = 0.85$ and is almost as large in the plane. For a charge carried with the material, the two powers are equal when $\Lambda_{0} \approx 2.5 \sqrt{G} \mu$ at $u = 0.5$ (2.3 at $u = 0.3$ and 2.9 at $u = 0.7$). Any appreciable charge makes the electromagnetic radiation dominate.

\section{Weakly nonlinear theory of the turning wave}\label{sec:weakly-nonlinear-theory}

\subsection{The slope law}\label{sec:slope-law}

Because waves of every lobe number turn at the speed $w$, the harmonics $3m$, $5m$, \ldots\ of a turning $m$-lobe wave are free waves that turn in step with it. Any nonlinearity therefore drives them in resonance. To find the resulting evolution, let the wave turn slowly relative to the rate $w/R$, at a local rate $w/R + \delta W$ that may vary along it. Equation~(\ref{eq:zeq}) then holds locally if $\partial \mathcal{L}/\partial \Pi = 0$ at every point. In an expansion about the ring, the in-plane fields respond locally to $\Pi = z'^{2}$. The response is local because $\partial \mathcal{L}/\partial \Pi$ vanishes at $V = w$, and with it the only term in the in-plane equations that depends on the lobe number. Apart from a uniform change of the turning rate, which Sec.~\ref{sec:turning-rate-finite} treats, the condition becomes
\begin{equation}
\rho u \, \delta W + 2 \beta \, \Pi = 0 . \label{eq:local}
\end{equation}
Here $\rho u$ is the derivative of $\partial \mathcal{L}/\partial \Pi$ with respect to $W$ at fixed rotation of the material. The coefficient $2\beta$ is its derivative with respect to $\Pi$ once the in-plane response is included (Appendix~\ref{app:coefficients-weakly-nonlinear}). For any equation of state,
\begin{equation}
\beta = \frac{n^{3} \rho \, u^{2} (u^{2} - c_{L}^{2})}{4 \sqrt{1 - u^{2}} \, (c_{L}^{2} + u^{2}) (1 + u^{2})^{2}} . \label{eq:beta}
\end{equation}
Equation~(\ref{eq:local}) states that each part of the wave turns at a rate fixed by its own slope. Let $\theta$ be the laboratory azimuth in the frame that turns at the rate $w/R$, and $q = \partial z/\partial\theta$ the slope. Then $\partial z/\partial t = -\delta W \, \partial z/\partial\theta$, and differentiation with respect to $\theta$ gives
\begin{equation}
\frac{\partial q}{\partial t} = \alpha \, q^{2} \frac{\partial q}{\partial \theta} , \qquad \alpha = \frac{6\beta}{\rho u} = \frac{3 u (1 - u^{2})(u^{2} - c_{L}^{2})}{2 R^{3} (c_{L}^{2} + u^{2})(1 + u^{2})^{2}} . \label{eq:slope}
\end{equation}
Equation~(\ref{eq:slope}) is a scalar conservation law, $\partial_{t} q + \partial_{\theta} (-\alpha q^{3}/3) = 0$, with a flux that is cubic in the slope. It is the slope law of the introduction. Along a characteristic the slope is constant, and the characteristic speed $-\alpha q^{2}$ depends on its square. A sinusoid $z = A \cos m\theta$ therefore steepens, and its characteristics first cross after the time
\begin{equation}
t_{*} = \frac{1}{|\alpha| m^{3} A^{2}} . \label{eq:tstar}
\end{equation}
At $t_{*}$ the slope is still finite, but its derivative, the curvature of the string, becomes infinite, and a kink forms. For a genuinely nonlinear hyperbolic system a smooth wave of height $A$ forms a shock after a time proportional to $1/A$ \cite{Lax64,John74}. The cubic flux of the slope law gives $1/A^{2}$ instead. In flap periods the time $t_{*}$ is
\begin{equation}
\frac{t_{*} \, m w}{2\pi R} = \frac{2 (c_{L}^{2} + u^{2})(1 + u^{2})}{3\pi m^{2} (1 - u^{2}) \, |u^{2} - c_{L}^{2}|} \left( \frac{R}{A} \right)^{2} , \label{eq:tflap}
\end{equation}
which contains the equation of state only through the two sound speeds. For $c_{L} = 0.5$, $m = 2$ and $A = 0.05R$, it is 23, 54, 133, 250 and 191 flap periods at $u = 0.1$, 0.3, 0.4, 0.6 and 0.7.

The steepening can be compared with the damping by gravitational radiation. By Eqs.~(\ref{eq:trad}) and (\ref{eq:tstar}), a wave forms kinks before it has radiated its energy when its height exceeds $A_{c}$, with
\begin{equation}
\left( \frac{A_{c}}{R} \right)^{2} = \frac{16\pi}{3} \, \frac{G\mu}{c^{2}} \, \frac{\rho u \, (c_{L}^{2} + u^{2})(1 + u^{2}) \, \mathcal{I}_{g}}{m \, (1 - u^{2}) \, |u^{2} - c_{L}^{2}|} . \label{eq:ac}
\end{equation}
The critical height also depends on the equation of state only through the two speeds and $\rho$. For the law (\ref{eq:law}) with $c_{L} = 0.5$ and a two-lobe wave, $t_{*}$ is $(0.7$ to $5) (R/A)^{2} R_{0}/c$ for $0.1 \leq u \leq 0.7$, away from $u = c_{L}$. The damping time (\ref{eq:trad}) is $(3$ to $11) (R_{0}/c)(c^{2}/G\mu)$ for $u = 0.3$ to 0.7. At these speeds the wave forms kinks before it is damped unless $A/R$ is below $(0.3$ to $1.4)(G\mu/c^{2})^{1/2}$.

The coefficient $\beta$ vanishes when the transverse and longitudinal sound speeds are equal. For the transonic string the two speeds are equal at every stretch, and the absence of steepening agrees with the integrability found by Carter \cite{Carter90}. For the law (\ref{eq:law}) they are equal only on the ring with $u = c_{L}$. On a straight Newtonian elastic string the transverse waves do not steepen at all, because the transverse family of the string equations is linearly degenerate \cite{KK80}. On the ring the wave is not a simple wave of that family. The curvature of the ring couples the bend to the in-plane motion, and the in-plane response produces the term $2\beta \Pi$ in Eq.~(\ref{eq:local}).

\subsection{Tests}\label{sec:tests}

\begin{figure}
\centering
\includegraphics[width=0.6\columnwidth]{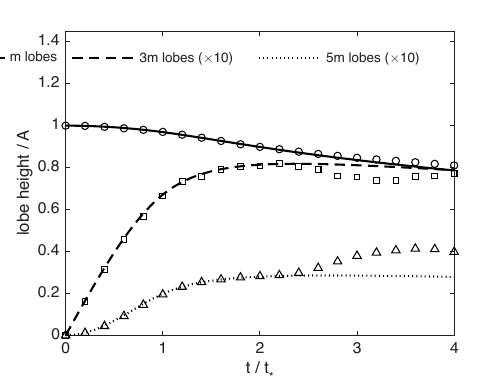}
\caption{Steepening of a two-lobe turning sinusoid of height $A = 0.05R$ at $u = 0.3$ and $c_{L} = 0.5$ ($t_{*} = 54$ flap periods). Heights of the $m$-, $3m$- and $5m$-lobe harmonics of $z$ against time, the last two multiplied by 10. Symbols are a direct integration of the string with 129 points, and lines are the entropy solution of the slope law (\ref{eq:slope}).}
\label{fig:steep}
\end{figure}

Equation~(\ref{eq:slope}) predicts that a sinusoid of height $A$ feeds its $3m$-lobe harmonic at the rate $|\beta| m^{3} A^{3}/(2 \rho u)$. In direct integrations with 33 points, $A = 0.02R$ and $m = 2$, the measured rates are 0.993 to 0.999 of the prediction for $u = 0.2$ to 0.7. At $u = c_{L} = 0.5$ the measured rate is $6 \times 10^{-8}$ of the height per flap period, against $5 \times 10^{-5}$ to $4 \times 10^{-4}$ at the other speeds. The steepening itself follows the characteristics. Figure~\ref{fig:steep} shows the $m$-, $3m$- and $5m$-lobe harmonics of $z$ for a sinusoid with $A = 0.05R$ at $u = 0.3$, from a direct integration with 129 points and from Eq.~(\ref{eq:slope}). Up to $0.75 t_{*}$, the $3m$-lobe harmonics agree to within about 3\% and the $5m$-lobe harmonics to within about 5\%.

To test the claim that the formulas hold for any equation of state, I repeated the tests for a relativistic Hookean string, whose energy per unit natural length is $1 + K (1/n - 1)^{2}/2$, with $K = 0.5$. Its longitudinal speed varies with the stretch and is 0.775 and 0.963 on the rings with $u = 0.2$ and 0.4. The measured rates of growth of the $3m$-lobe harmonic are 0.991 and 0.996 of the prediction. The turning rates of Sec.~\ref{sec:turning-rate-finite} agree with Eq.~(\ref{eq:kappa}) to within $3 \times 10^{-4}$. Section~\ref{sec:vorton-model} gives the corresponding tests for the Carter--Peter model.

\subsection{Turning rate at finite height}\label{sec:turning-rate-finite}

\begin{figure}
\centering
\includegraphics[width=0.6\columnwidth]{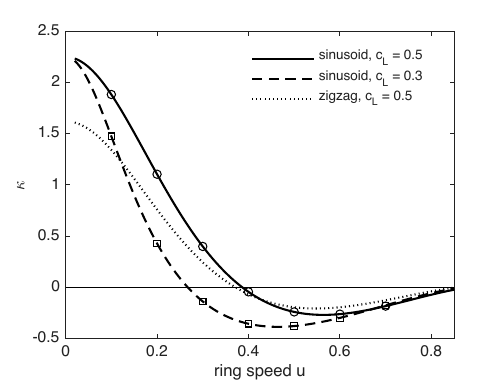}
\caption{Shift of the turning rate at fixed angular momentum, $W R/w - 1 = \kappa (A/R)^{2}$, for two-lobe waves. Solid and dashed lines are Eq.~(\ref{eq:kappa}) for $c_{L} = 0.5$ and 0.3. Circles and squares are computed rotating waves restricted to their fundamental harmonic. The dotted line is the zigzag wave of Sec.~\ref{sec:zigzag-rotating-waves} for $c_{L} = 0.5$.}
\label{fig:kappa}
\end{figure}

For a sinusoid of height $A$ at fixed angular momentum, the turning rate shifts by $W R/w - 1 = \kappa \, (A/R)^{2}$, with $u$ the speed of the ring of equal $L_{z}$. For any equation of state,
\begin{equation}
\kappa = - \frac{m^{2} (1 - u^{2}) \left[ 33u^{8} - 10u^{6} - 11u^{4} + c_{L}^{2} (34u^{6} - 28u^{4} + 2u^{2}) + c_{L}^{4} (9 - 26u^{2} - 3u^{4}) \right]}{16 (c_{L}^{2} + u^{2})(1 + u^{2})^{2} \left[ u^{4} - 3u^{2} + c_{L}^{2} (3u^{2} - 1) \right]} . \label{eq:kappa}
\end{equation}
The derivation balances the $m$-lobe harmonic of Eq.~(\ref{eq:zeq}), which I call the fundamental, against the uniform and $2m$-lobe responses of the ring (Appendix~\ref{app:coefficients-weakly-nonlinear}). At low speed $\kappa \to 9m^{2}/16$, and at $u = c_{L}$, $\kappa = -m^{2} u^{2} (1 - u^{2})/[2 (1 + u^{2})^{2}]$. For $c_{L} = 0.5$ and $m = 2$ the shift changes sign at $u = 0.3865$. A small wave therefore turns faster as it grows on a slowly spinning ring, and slower on a fast one. Because the harmonics are driven in resonance, a smooth wave of finite height is not an exact rotating wave. The residual of a solver that keeps all harmonics falls only as $A^{3}$. I tested Eq.~(\ref{eq:kappa}) with a solver that keeps only the fundamental harmonic of $z$ and converges to machine precision. At a height of $0.01R$ the computed $\kappa$ for $m = 2$ differs from Eq.~(\ref{eq:kappa}) by at most $4 \times 10^{-4}$, for $c_{L} = 0.5$ and 0.3 and $u = 0.1$ to 0.7 (Fig.~\ref{fig:kappa}). The difference falls as $A^{2}$.

\section{Waves with kinks}\label{sec:waves-kinks}

\subsection{Zigzag rotating waves}\label{sec:zigzag-rotating-waves}

Equation~(\ref{eq:slope}) has steady solutions in which the slope takes only the values $\pm q_{*}$ and $z$ is a triangle wave. For the full string such a zigzag is an exact rotating wave. Its slope has one magnitude everywhere. The quantity $\Pi$, the stretch and the tension are uniform, and the in-plane shape is a circle of radius $r$. Between the kinks Eq.~(\ref{eq:zeq}) holds trivially. At a kink it requires $(\partial \mathcal{L}/\partial \Pi) \, z'$ to be continuous. Because $z'$ changes sign there, the requirement is $\partial \mathcal{L}/\partial \Pi = 0$ at $\Pi = q_{*}^{2}$. The kinks are then contact discontinuities of the transverse family, which move relative to the material at the transverse sound speed and conserve energy. The zigzag is fixed by $\partial \mathcal{L}/\partial \Pi = 0$, $\partial \mathcal{L}/\partial r = 0$ and the angular momentum. For $m = 2$, $c_{L} = 0.5$ and a height of $0.05R$, its turning rate exceeds that of the linear wave by $6.07 \times 10^{-4}$ at $u = 0.3$. It falls short of that rate by $4.86 \times 10^{-4}$ at $u = 0.5$ and by $3.17 \times 10^{-4}$ at $u = 0.7$. In direct integrations with 129 and 257 points the pattern turns at the predicted rate to within $5 \times 10^{-6}$.

A zigzag is not stable, however. A corner rounded by any amount contains intermediate slopes. By Eq.~(\ref{eq:slope}) these slopes move at different speeds, and they open the corner. I tested the opening of a rounded corner on the Newtonian loop of Sec.~\ref{sec:newtonian-limit}, which obeys a slope law of the same form. A zigzag whose corners are rounded over about 0.15 rad opens at its corners as Eq.~(\ref{eq:slope}) predicts. Its fundamental agrees with the prediction to within 0.1\% over $t_{*}$, with 257 and 513 points. In the relativistic integrations a sharp zigzag at $u = 0.3$ loses 0.5\% to 1\% of its $3m$-lobe content in 20 flap periods, because the truncated Fourier series rounds its corners. At $u = c_{L}$ no change is seen.

\subsection{Decay of a wave with kinks}\label{sec:decay-wave-kinks}

The elastic model does not determine the motion after $t_{*}$. Its equations are a hyperbolic system of conservation laws. Once the slope is discontinuous, their weak solutions are not unique without a rule for the discontinuities. The rule comes from physics on scales that the elastic model leaves out. I consider the case in which the kinks dissipate energy.

To select this case I add a small viscous acceleration to the string, $\epsilon (\partial_{\lambda}^{2} + 1) \mathbf{v}$ in the plane and $\epsilon \, \partial_{\lambda}^{2} v_{z}$ out of it. The added term leaves the spinning ring unchanged (Appendix~\ref{app:numerical-method}). A small turning wave then diffuses with the coefficient $D = \epsilon (1 - u^{2})/2$, as I confirmed from the decay of small waves at $u = 0.3$ and 0.7. The slope law becomes
\begin{equation}
\frac{\partial q}{\partial t} = \alpha \, q^{2} \frac{\partial q}{\partial \theta} + D \frac{\partial^{2} q}{\partial \theta^{2}} . \label{eq:visc}
\end{equation}
The viscous string and Eq.~(\ref{eq:visc}) both have smooth solutions, which can be computed to convergence and compared without ambiguity. Table~\ref{tab:visc} gives the height of the fundamental for a two-lobe sinusoid of height $0.1R$. I measure the viscosity by $D m^{2} t_{*}$, the fraction by which viscosity alone would damp the fundamental in the time $t_{*}$. The string and the viscous slope law agree to within 0.7\% at every viscosity, at speeds on both sides of $u = c_{L}$. As $D$ decreases, the solutions of Eq.~(\ref{eq:visc}) tend to the entropy solution of Eq.~(\ref{eq:slope}). The entropy solution is the weak solution whose shocks satisfy the condition of Oleinik and Liu for a flux that is not convex \cite{Liu76}. With a small dissipation the string therefore follows the entropy solution of the slope law. I computed that solution with a second-order finite-volume scheme. Starting from a sinusoid, it has two shocks in each lobe period $2\pi/m$, and $2m$ around the loop.

\begin{table}
\caption{Height of the fundamental of a two-lobe turning sinusoid of initial height $A = 0.1R$, in units of $A$, for $c_{L} = 0.5$. The string with a small viscosity ($N$ points) is compared with the viscous slope law (\ref{eq:visc}). The last rows give the limit of small viscosity.}
\centering
\begin{tabular}{l l l c c c c}
\hline
$u$ & $D m^{2} t_{*}$ & & $t = t_{*}$ & $2t_{*}$ & $3t_{*}$ & $4t_{*}$ \\
\hline
0.3 & 0.284 & string, $N = 129$ & 0.741 & 0.559 & 0.417 & 0.316 \\
 & & slope law & 0.746 & 0.558 & 0.419 & 0.316 \\
0.3 & 0.142 & string, $N = 257$ & 0.849 & 0.728 & 0.622 & 0.537 \\
 & & slope law & 0.854 & 0.727 & 0.623 & 0.537 \\
0.3 & 0.071 & string, $N = 513$ & 0.908 & 0.820 & 0.741 & 0.674 \\
 & & slope law & 0.911 & 0.819 & 0.741 & 0.675 \\
0.7 & 0.298 & string, $N = 257$ & 0.734 & 0.541 & 0.401 & 0.297 \\
 & & slope law & 0.736 & 0.543 & 0.402 & 0.298 \\
0.7 & 0.149 & string, $N = 513$ & 0.847 & 0.716 & 0.610 & 0.522 \\
 & & slope law & 0.848 & 0.718 & 0.612 & 0.523 \\
\hline
 & 0.010 & slope law & 0.961 & 0.890 & & 0.776 \\
 & 0.003 & slope law & 0.967 & 0.896 & & 0.784 \\
 & 0 & entropy solution & 0.969 & 0.898 & 0.836 & 0.787 \\
\hline
\end{tabular}
\label{tab:visc}
\end{table}

Without any dissipation, the direct integration follows the entropy solution up to about $2t_{*}$ (Fig.~\ref{fig:steep}). At $2t_{*}$ the height of the fundamental is 0.899 of its initial value with 129 points, against 0.898 for the entropy solution. Beyond $2t_{*}$ the integration does not converge, because its energy passes to the shortest waves the grid can hold. Its values depend on the resolution already at $2t_{*}$, where 65 points give 0.906. At $4t_{*}$ the height is 0.810, against 0.787 for the entropy solution. A truncated Fourier series without dissipation regularizes the kinks by dispersion. The limits of small dispersion and of small viscosity of a conservation law differ, as Lax and Levermore showed for the Korteweg--de Vries equation \cite{LL83}. I therefore do not take the undamped integrations beyond $2t_{*}$ as a result for the string.

\begin{figure}
\centering
\includegraphics[width=0.6\columnwidth]{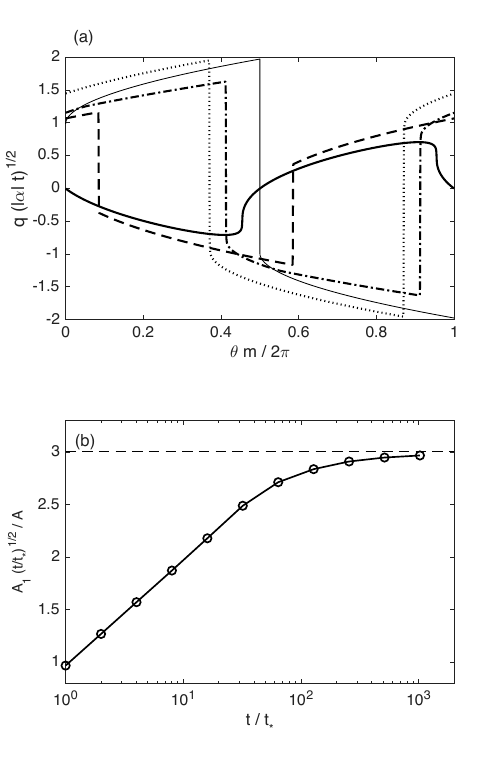}
\caption{Decay of a wave whose kinks dissipate, from the entropy solution of Eq.~(\ref{eq:slope}) starting from a sinusoid. (a) Scaled slope $q (|\alpha| t)^{1/2}$ over one lobe period at $t/t_{*} = 1$ (solid), 4 (dashed), 32 (dash-dotted) and 1024 (dotted), with the similarity solution (thin line). (b) Scaled height of the fundamental, $A_{1} (t/t_{*})^{1/2}/A$, against $t/t_{*}$, with the limit $C = 3.0045$ of Eq.~(\ref{eq:decay}) (dashed).}
\label{fig:decay}
\end{figure}

At late times each shock joins a slope on its left to minus half that slope on its right, and it moves at the characteristic speed of its right state. The entropy solution then approaches a similarity form,
\begin{equation}
q = t^{-1/2} g(\xi) , \qquad \xi = \theta - b \ln t , \label{eq:sim}
\end{equation}
in which the shocks drift logarithmically. Between shocks $\xi = |\alpha| g^{2} - 2 b \ln |g| + \mathrm{const}$. The shocks join $g_{0}$ to $-g_{0}/2$, the drift rate is $b = |\alpha| g_{0}^{2}/4$, and the half period fixes $|\alpha| g_{0}^{2} (3/4 - \tfrac{1}{2} \ln 2) = \pi/m$ (Appendix~\ref{app:similarity-solution-slope}). The height $A_{1}$ of the fundamental then decays as
\begin{equation}
A_{1} \to \frac{C}{\sqrt{|\alpha| m^{3} t}} , \qquad C = 3.0045 , \label{eq:decay}
\end{equation}
independent of the initial height. In terms of the initial height, $A_{1}/A \to C (t_{*}/t)^{1/2}$. The mean square slope $\langle q^{2} \rangle$, with $\langle \; \rangle$ the average around the loop, tends to $10.86 \, \langle q_{0}^{2} \rangle \, t_{*}/t$, with $q_{0}$ the initial slope. Figure~\ref{fig:decay} shows the profile approaching the similarity form. It also shows $A_{1} (t/t_{*})^{1/2}/A$ approaching $C$ slowly, with the values 2.91, 2.95 and 2.97 at 256, 512 and 1024 $t_{*}$, because the shocks drift logarithmically.

\subsection{Radiation of a wave with kinks}\label{sec:radiation-wave-kinks}

To first order in the slope, the parts of a wave with different lobe numbers radiate independently. All of them turn at the speed $w$. The part with $j$ lobes radiates at the frequency $j w/R$, and the powers add. Let $\hat{q}_{j}$ be the height of the $j$-lobe harmonic of the slope $q$. The $j$-lobe harmonic of $z$ then has the height $\hat{q}_{j}/j$, and Eqs.~(\ref{eq:Gg}) and (\ref{eq:Ew}) give
\begin{equation}
P_{g} = 4\pi^{2} G \rho^{2} u^{2} w^{2} \sum_{j} j^{2} \, \mathcal{I}_{g}(u, j) \left( \frac{\hat{q}_{j}}{R} \right)^{2} , \qquad E_{\mathrm{wave}} = \frac{\pi \rho \, u w}{R} \sum_{j} \hat{q}_{j}^{2} , \label{eq:Psum}
\end{equation}
with $\mathcal{I}_{g}(u, j)$ the integral of Eq.~(\ref{eq:Gg}) for $j$ lobes. I checked Eq.~(\ref{eq:Psum}) on the numerical string with a wave that has two-lobe and six-lobe parts. The powers of its two harmonics agree with Eq.~(\ref{eq:Psum}) to within $2 \times 10^{-4}$ at $u = 0.3$, 0.5 and 0.7.

\begin{figure}
\centering
\includegraphics[width=0.6\columnwidth]{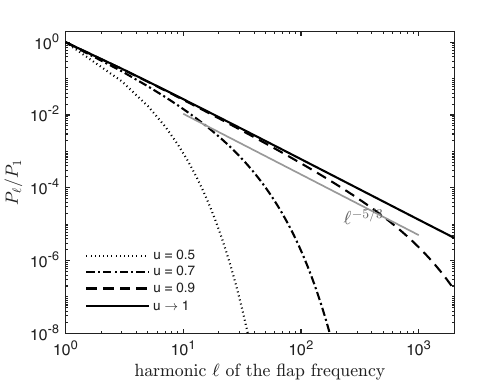}
\caption{Gravitational-wave spectrum of a wave with kinks. Power at the $\ell$-th harmonic of the flap frequency, relative to the fundamental, for the similarity profile of Sec.~\ref{sec:decay-wave-kinks} with $m = 2$, from Eq.~(\ref{eq:Psum}). The gray line is the power law $\ell^{-5/3}$.}
\label{fig:gwspec}
\end{figure}

A wave with $m$ lobes and kinks contains the lobe numbers $j = \ell m$, with $\ell$ odd. At a kink the slope jumps, and the harmonics of the slope then fall as $1/\ell$. The terms of the power fall as $\mathcal{I}_{g}(u, \ell m)$. For $w \to 1$ and large $j$ I find $\mathcal{I}_{g} \to 0.52 \, j^{-5/3}$, and the power at the $\ell$-th harmonic of the flap frequency falls as $\ell^{-5/3}$. Kinks on Nambu--Goto loops radiate with this power law \cite{VS00,DV01,OMS10,SS24}, and searches for gravitational waves from cosmic strings use it \cite{LVK21}. For $w < 1$ the terms follow the power law up to lobe numbers of order $\gamma_{w}^{3}$, with $\gamma_{w} = (1 - w^{2})^{-1/2} = (1 + u^{2})/(1 - u^{2})$. Beyond that they fall exponentially, as the harmonics of synchrotron radiation do \cite{Jackson99}. For $u = 0.7$ and 0.9, the product $\mathcal{I}_{g} j^{5/3}$ at $j = 4\gamma_{w}^{3}$ is less than a tenth of its value at small $j$. Figure~\ref{fig:gwspec} shows the spectrum for the similarity profile of Sec.~\ref{sec:decay-wave-kinks}.

The sum converges. For the similarity profile with $m = 2$, the power is 1.01, 1.11, 1.31 and 1.51 times that of its fundamental at $u = 0.3$, 0.5, 0.7 and 0.9, and 1.56 times in the limit $u \to 1$. For the entropy solution at $u = 0.7$ the factor is 1.10, 1.22 and 1.29 at $t_{*}$, $2t_{*}$ and $4t_{*}$. The energy of the similarity profile is 1.20 times that of its fundamental at every speed. For the zigzag of Sec.~\ref{sec:zigzag-rotating-waves} the power is at most 1.66 times that of the fundamental, and the energy is $\pi^{2}/8$ times. The damping time of the similarity profile is between 0.77 and 1.19 times the value (\ref{eq:trad}) for a sinusoid of the same fundamental.

\section{The Newtonian limit}\label{sec:newtonian-limit}

At low speed, with $u/c_{L}$ fixed, the law (\ref{eq:law}) becomes a Newtonian string with the tension $T = c_{L}^{2} (1 - n)$. The method of Sec.~\ref{sec:model-rotating-waves} applies to a Newtonian string with any tension law $T(n)$, with mass 1 per unit natural length and natural length $2\pi$. A ring of radius $R = 1/n$ spins at the speed $u = c_{T}$, with $c_{T}^{2} = T/n$. Its turning waves turn at the angular velocity $2u/R$, the low-speed limit of $w/R$ \cite{T26}. With $c_{L}^{2} = -\mathrm{d}T/\mathrm{d}n$, the coefficients become
\begin{equation}
\beta = \frac{n^{4} c_{T}^{2} (c_{T}^{2} - c_{L}^{2})}{4 (c_{T}^{2} + c_{L}^{2})} , \qquad \frac{\kappa}{m^{2}} = \frac{(c_{L}^{2} - c_{T}^{2})(11 c_{T}^{2} + 9 c_{L}^{2})}{16 (c_{T}^{2} + c_{L}^{2})(3 c_{T}^{2} + c_{L}^{2})} , \label{eq:newton}
\end{equation}
with $\rho u = n u = u/R$. The relativistic formulas (\ref{eq:beta}) and (\ref{eq:kappa}) reduce to Eq.~(\ref{eq:newton}) at low speed. In the Newtonian loop both the steepening and the shift of the turning rate vanish when $c_{T} = c_{L}$. For Keller's linear string, whose tension is proportional to its stretched length ($T = 1/n$), the two speeds are equal at every stretch. The result agrees with Keller's finding that the equations of motion of that string are linear \cite{Keller59}. For a Hookean string, $T = 1/n - 1$, the turning waves of the loop of Ref.~\cite{T26} form kinks. A two-lobe wave of height $0.05R$ at 30\% stretch forms them in 34 flap periods. Relativistically the steepening still vanishes at $u = c_{L}$, but the shift of the turning rate does not.

The zigzag of Sec.~\ref{sec:zigzag-rotating-waves} also has a simple Newtonian form. For any tension law it turns at exactly twice the angular velocity of its own material, $W = 2(W + s)$, at every height. The material turns at the rate given by $(W + s)^{2} = n_{z} T(n_{z})$, where $1/n_{z} = (r^{2} + q_{*}^{2})^{1/2}$ is the uniform stretch of the zigzag. At fixed angular momentum, the turning rate of a zigzag of peak height $A$ shifts by $(c_{L}^{2} - c_{T}^{2})/(3c_{T}^{2} + c_{L}^{2}) \, (2m/\pi)^{2} (A/R)^{2}$. The shift of the relativistic zigzag reduces to this value at low speed. At $c_{L} = 0.005$ and $u/c_{L} = 0.2$, 0.5 and 1.5 the two agree to within 2 parts in $10^{4}$.

\section{A vorton model}\label{sec:vorton-model}

\subsection{The Carter--Peter model}\label{sec:carter-peter-model}

The string models of vortons are elastic strings in the sense of Sec.~\ref{sec:model-rotating-waves}, and a circular vorton is the spinning ring with $u = c_{T}$ \cite{CM93}. The results above apply to a vorton once its two sound speeds are known along its family of states. I take the model of Carter and Peter for Witten's superconducting strings \cite{CP95}, in the form used by Martin and Peter \cite{MP99}. The model has a mass scale $M$, the energy scale of the string itself, and a second scale $M_{*}$ fixed by the mass of the current carrier. Carter and Peter write $m$ and $m_{*}$, and I use capitals because $m$ is the lobe number here. For a spacelike current (the magnetic regime) the state is labelled by a parameter $\zeta_{m}$, the square of the density of the timelike conserved current in units of $M_{*}^{2}$, and
\begin{equation}
U = M^{2} + \frac{M_{*}^{2}}{2} \frac{\zeta_{m}}{1 + \zeta_{m}} , \qquad T = M^{2} - \frac{M_{*}^{2}}{2} \frac{\zeta_{m} (1 - \zeta_{m})}{(1 + \zeta_{m})^{2}} , \qquad c_{L}^{2} = \frac{1 - 3\zeta_{m}}{1 + \zeta_{m}} , \label{eq:cpmag}
\end{equation}
for $0 \leq \zeta_{m} < 1/3$. For a timelike current (the electric regime) the state is labelled by a parameter $\zeta_{e}$, and
\begin{equation}
T = M^{2} + \frac{M_{*}^{2}}{2} \ln (1 - \zeta_{e}) , \qquad U = T + \frac{M_{*}^{2} \zeta_{e}}{1 - \zeta_{e}} , \qquad c_{L}^{2} = \frac{1 - \zeta_{e}}{1 + \zeta_{e}} , \label{eq:cpele}
\end{equation}
for $0 \leq \zeta_{e} < 1 - \exp(-2M^{2}/M_{*}^{2})$. In this regime the square of the density of the timelike current is $\zeta_{e}/(1 - \zeta_{e})^{2}$ in units of $M_{*}^{2}$. Martin and Peter write $\nu_{*}^{2}$ and $X_{*}$ for $\zeta_{m}$ and $\zeta_{e}$. In both regimes $c_{T}^{2} = T/U$ and $c_{L}^{2} = -\mathrm{d}T/\mathrm{d}U$. The two regimes meet at the chiral state $\zeta_{m} = \zeta_{e} = 0$, where $U = T = M^{2}$ and both speeds equal the speed of light. The model depends on the single ratio $M_{*}^{2}/M^{2}$. In the usual examples $M_{*}$ is small compared with $M$ \cite{CP95}, and Martin and Peter consider values of $M_{*}^{2}/M^{2}$ from $10^{-4}$ to 1 \cite{MP99}. Equations~(\ref{eq:cpmag}) and (\ref{eq:cpele}) are the models of the fourth and fifth kinds of Carter and Peter. Carter and Peter relate the mass parameters of the two by a factor $\sqrt{2}$, which makes the two forms agree for weak currents. Martin and Peter use one parameter for both regimes, and I follow them. With the choice of Carter and Peter, the magnetic results below hold with $M_{*}^{2}$ replaced by $2M_{*}^{2}$.

\begin{figure}
\centering
\includegraphics[width=0.6\columnwidth]{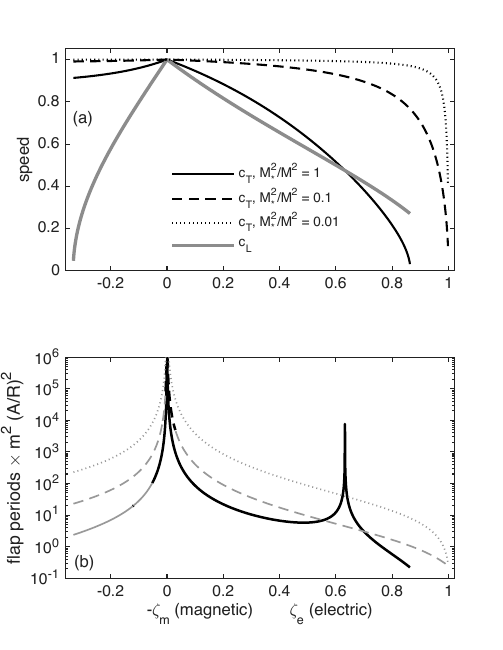}
\caption{The Carter--Peter model, from the magnetic regime (plotted as $-\zeta_{m}$) through the chiral state to the electric regime ($\zeta_{e}$). (a) Transverse speed $c_{T}$, the speed of the vorton ring, and longitudinal speed $c_{L}$. (b) Flap periods before a turning wave of height $A$ forms kinks, times $m^{2} (A/R)^{2}$, with the line styles of (a). Gray marks the states whose ring is linearly unstable.}
\label{fig:vorton}
\end{figure}

Figure~\ref{fig:vorton}(a) shows the two speeds. The longitudinal speed does not depend on $M_{*}^{2}/M^{2}$. For a small mass ratio the energy and the tension both stay close to $M^{2}$, and the ring is fast. Near the chiral state $1 - u^{2} \approx (M_{*}^{2}/M^{2}) \zeta_{m}$ in the magnetic regime and $(M_{*}^{2}/M^{2}) \zeta_{e}$ in the electric regime. As a check of the cubic (\ref{eq:cubic}) on this model, I find that every electric state is stable when $M_{*}^{2}/M^{2} > 0.667$. Below this value the first unstable mode is the oval, $j = 2$. Martin found that every electric vorton is stable when $M_{*}^{2}/M^{2} > 0.68$ \cite{Martin00}, and Martin and Peter quote 0.65 \cite{MP99}. For $M_{*}^{2}/M^{2} = 10^{-4}$, the magnetic states with $\zeta_{m} = 0.05$ to 0.3 first become unstable at lobe numbers of 18\,000 to 27\,000. The result agrees with their statement that the first unstable mode is then above a thousand. For $M_{*}^{2}/M^{2} = 1$ the stable states are all the electric states and the magnetic states with $\zeta_{m}$ below about 0.05. For $M_{*}^{2}/M^{2} = 0.1$ they are the states with $\zeta_{m}$ below about 0.005 and $\zeta_{e}$ below about 0.03, together with a narrow band of slowly rotating states of very large current at the end of the electric branch, $1 - \zeta_{e} \lesssim 2 \times 10^{-7}$, where $u \lesssim 7 \times 10^{-4}$. The band contains the states with $c_{T} < c_{L}$, which are stable for any equation of state \cite{Martin94}. Martin found both families of stable vortons \cite{Martin00}. For smaller ratios the first family lies closer still to the chiral state.

\subsection{Kink formation and radiation}\label{sec:kink-formation-radiation}

Figure~\ref{fig:vorton}(b) shows the number of flap periods before a turning wave forms kinks, from Eq.~(\ref{eq:tflap}). Near the chiral state the transverse speed exceeds the longitudinal speed for the mass ratios considered here, and the waves steepen. Both speeds approach the speed of light there, and the steepening is slow. To lowest order in $\zeta_{m}$ and $\zeta_{e}$,
\begin{equation}
\frac{t_{*} \, m w}{2\pi R} \approx \frac{8 M^{4}}{3\pi M_{*}^{2} (4M^{2} - M_{*}^{2}) \, \zeta_{m}^{2}} \, \frac{R^{2}}{m^{2} A^{2}} \quad \mbox{(magnetic)} , \qquad \frac{8 M^{4}}{3\pi M_{*}^{2} (2M^{2} - M_{*}^{2}) \, \zeta_{e}^{2}} \, \frac{R^{2}}{m^{2} A^{2}} \quad \mbox{(electric)} . \label{eq:chiral}
\end{equation}
The time to form kinks becomes infinite at the chiral state. The chiral string model, which describes that state, is integrable \cite{CP99,DKPS00,BOV01}. For $M_{*}^{2}/M^{2} = 1$ and the electric state $\zeta_{e} = 0.4$, where $u = 0.73$ and $c_{L} = 0.65$, a two-lobe wave of height $0.05R$ forms kinks after 660 flap periods. For $M_{*}^{2}/M^{2} = 1$ the two speeds are equal at $\zeta_{e} = 1 - \mathrm{e}^{-1} = 0.632$, the limit of supersonic propagation found by Carter and Peter \cite{CP95}, and there the wave does not steepen. For $M_{*}^{2}/M^{2} = 0.1$ and the stable magnetic state $\zeta_{m} = 0.005$, the time is $9 \times 10^{6}$ flap periods. On the slowly rotating stable states of this model a two-lobe wave forms kinks after 0.07 to 0.2 times $(R/A)^{2}$ flap periods over most of the band, and later near the state where $u = c_{L}$, at which it does not steepen. A flap period is long there, however, because $u$ is below $10^{-3}$. Apart from the slowly rotating vortons of very large current, the stable vortons of a model with a small mass ratio lie near the chiral state, and their waves take a long time to form kinks. Stability near the chiral state was also found for Witten's bosonic model \cite{MP95} and, for pinching instabilities, in field theory \cite{BC23}.

I tested the formulas directly on this model with $M_{*}^{2}/M^{2} = 1$, starting from rotating waves restricted to their fundamental harmonic. For the electric states with $u = 0.3$, 0.7 and 0.9 and a height of $0.02R$, the measured growth rates of the $3m$-lobe harmonic are 0.998, 1.000 and 1.004 of the prediction. At that height the turning rates agree with Eq.~(\ref{eq:kappa}) to within $3 \times 10^{-4}$, and the energies above the ring agree with Sec.~\ref{sec:energy-wave-radiative} to within $2 \times 10^{-3}$. For the magnetic state with $u = 0.978$, the ratio of the growth rates is 1.085, 1.021 and 1.005 at heights of $0.05R$, $0.025R$ and $0.0125R$. The difference from the slope law falls as the square of the height, and it is larger on a fast ring.

For a vorton the product $\mu\rho$ is $U/c^{2}$, with $U$ the energy per unit length of the ring. The gravitational power of a small wave on a vorton is then $P_{g} = (\Gamma_{g}/\rho^{2}) (G U^{2}/c^{3}) (A/R)^{2}$, where $\Gamma_{g}/\rho^{2}$ depends on $u$ and $m$ alone. As $u \to 1$ the ratio $\Gamma_{g}/\rho^{2}$ tends to 61.5 for $m = 2$ and to 179 for $m = 3$. The damping time (\ref{eq:trad}) then tends to $0.20 \, (R/c)(c^{4}/GU)$ for $m = 2$. Babichev and Dokuchaev computed the radiation of small oscillations of chiral loops near the vorton state \cite{BD02,BD03}. For a chiral ring that oscillates radially they found the coefficient $K_{\mathrm{gr}} = 4.73$ in their normalization. Their oscillation lies in the plane of the ring, and I have not compared their numbers with the out-of-plane values given here. For $M_{*}^{2}/M^{2} = 1$, the critical height of Eq.~(\ref{eq:ac}) is $A_{c} = 4.1 \, R \, (GU/c^{4})^{1/2}$ at the electric state $\zeta_{e} = 0.4$, and $21 \, R \, (GU/c^{4})^{1/2}$ at the magnetic state $\zeta_{m} = 0.05$. For $GU/c^{4} = 10^{-7}$ a two-lobe wave forms kinks before it is damped if its height exceeds $1.3 \times 10^{-3} R$ on the first of these vortons and $6.5 \times 10^{-3} R$ on the second. Near the chiral state $A_{c} \approx 1.04 \, R \, (GU/c^{4})^{1/2}/\zeta_{m}$ for $M_{*}^{2}/M^{2} = 1$ and $m = 2$. For the stable state $\zeta_{m} = 0.005$ of $M_{*}^{2}/M^{2} = 0.1$ the coefficient is 580. For $GU/c^{4} = 10^{-7}$ a wave on such a vorton is damped by gravitational radiation before it forms kinks, unless its height exceeds $0.18R$. For lighter strings the critical height falls as $U^{1/2}$. The electromagnetic power follows from Eq.~(\ref{eq:Pe}), with $I_{e} = \Lambda_{e} u$ in the electric regime and $I_{e} = \Lambda_{e}/u$ in the magnetic regime.

\subsection{A vorton followed through its kinks}\label{sec:vorton-followed-through}

\begin{figure}
\centering
\includegraphics[width=0.6\columnwidth]{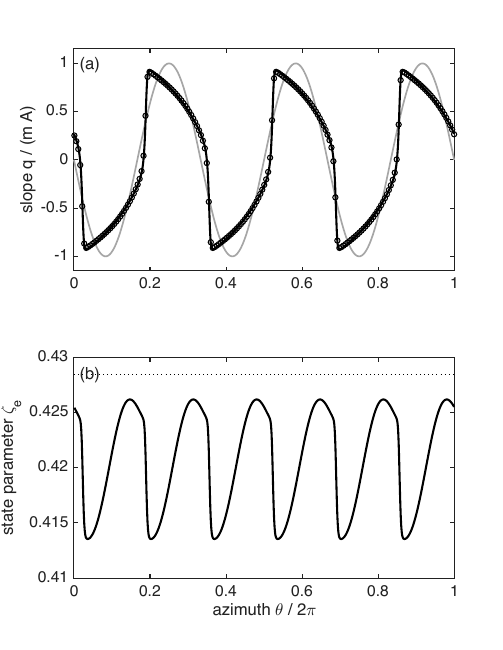}
\caption{A vorton followed through the formation of its kinks. Carter--Peter model with $M_{*}^{2}/M^{2} = 1$ and $u = 0.7$, three-lobe wave of height $0.1R$ at $t = 2t_{*}$. (a) Slope around the loop for the string with 769 points (circles, every fourth point) and for the viscous slope law (line). The gray line is the initial sinusoid. (b) State parameter $\zeta_{e}$ along the string. The dotted line is its value on the ring.}
\label{fig:kinks}
\end{figure}

To see the kinks form on a vorton, I integrated a three-lobe turning wave of height $0.1R$ on two rings of the model with $M_{*}^{2}/M^{2} = 1$. The rings are the electric states with $u = 0.7$ ($\zeta_{e} = 0.43$), where $c_{T} > c_{L}$, and with $u = 0.3$ ($\zeta_{e} = 0.75$), where $c_{T} < c_{L}$. The string has the small viscosity of Sec.~\ref{sec:decay-wave-kinks}, with $D m^{2} t_{*} = 0.02$. A small wave on these rings diffuses with the coefficient $D = \epsilon (1 - u^{2})/2$, as on the string of Sec.~\ref{sec:waves-kinks}. Figure~\ref{fig:kinks}(a) shows the slope around the loop at $2t_{*}$ for $u = 0.7$, where $t_{*}$ is 68 flap periods. Six steep fronts have formed, two in each lobe period, at the places where the viscous slope law (\ref{eq:visc}) puts them. The root-mean-square difference between the slope of the string and that of the law is 1.5\% of the largest slope. The fundamentals differ by 0.15\%, and the $3m$- and $5m$-lobe harmonics by 3\%. Runs with 513 and 769 points give the same harmonics to four digits. At each front the state parameter $\zeta_{e}$ of the string changes sharply, by 0.013 (Fig.~\ref{fig:kinks}(b)). The fronts are thus shocks in the current as well as kinks in the shape. At $u = 0.3$, where $t_{*}$ is 13 flap periods and $\alpha$ has the opposite sign, six fronts form in the same way and face the other way. There the slope agrees with the law to within 4\%, and the fundamental to within 1.1\%.

Cordero-Cid, Martin and Peter evolved loops of this model in three dimensions \cite{CMP02}. For a perturbation out of the plane they reported twice as many shock fronts as lobes in the magnetic regime, and twice as many kinks as lobes in the electric regime. They attributed the fronts to a nonlinear coupling of the transverse mode to the longitudinal one. Their loops are far from circular, and a quantitative comparison is not possible. The slope law accounts for the count, two shocks in each lobe period (Fig.~\ref{fig:kinks}). It also identifies the coupling as the in-plane response to the square of the slope, which enters Eq.~(\ref{eq:local}) through $\beta$. At a shock of the slope law the square of the slope jumps, and the stretch of the string jumps with it.

\section{Discussion}\label{sec:discussion}

The out-of-plane waves of a spinning elastic loop have no dispersion, relativistic or not \cite{CM93,Martin94,T26}. Waves with any number of lobes turn at the relativistic sum of the rotation speed with itself. A smooth wave of finite height steepens and forms kinks, unless the transverse and longitudinal sound speeds are equal. By Eq.~(\ref{eq:tflap}), the number of flap periods before the kinks form depends only on the two sound speeds, the lobe number and the height of the wave relative to the radius. The result applies to a rotating loop of any elastic string, and in particular to the string models used for vortons. Among those models the transonic string is the exception. It is the model that Nielsen obtained by projecting onto four dimensions a Nambu--Goto string that also moves in a compact fifth dimension \cite{Nielsen80}. The motion in the fifth dimension appears in four dimensions as a conserved current on the string. Carter and Peter identified Nielsen's model as the one whose energy per unit length and tension have a constant product, which makes the two sound speeds equal \cite{CP95}. The transonic string, whose smooth waves never steepen, is thus the projection of a Nambu--Goto worldsheet in five dimensions, whose equations of motion are linear in the conformal gauge \cite{VS00}. For the Carter--Peter model the two speeds differ, but they approach each other and the speed of light at the chiral state. The kinks therefore form slowly on nearly chiral vortons, which are the stable vortons of small current when the mass ratio is small.

For a cosmic string loop, Eq.~(\ref{eq:ac}) compares the time to form kinks with the time to radiate the energy of the wave. For the law (\ref{eq:law}) the wave forms kinks first unless its height is below $10^{-4}$ to $4 \times 10^{-4}$ of the radius, for $G\mu/c^{2} = 10^{-7}$ (Sec.~\ref{sec:slope-law}). Above that height, a wave on such a loop changes its shape long before it loses its energy to gravitational radiation. Its radiation is then that of a wave with kinks. The total power of such a wave exceeds the power of a sinusoid of the same fundamental by a factor of at most 1.7 (Sec.~\ref{sec:radiation-wave-kinks}). Its spectrum is that of a kink up to a cutoff fixed by the speed of the wave. On a nearly chiral vorton the order is reversed (Sec.~\ref{sec:vorton-model}).

What follows the kinks depends on physics below the scale of the elastic description, such as the structure of the string core or the dynamics of its current. Cordero-Cid et al. argue that shocks and kinks on a current-carrying string lead to the emission of charge carriers \cite{CMP02}, which would dissipate energy at the kinks. On Nambu--Goto loops gravitational back-reaction does not round kinks off, though it may straighten them \cite{WO17}, and Copeland et al.\ argue that on superconducting loops the electromagnetic self-interaction slowly straightens kinks \cite{CHHT88}. If the small-scale physics dissipates energy there, however weakly, the results of Sec.~\ref{sec:waves-kinks} apply. The wave follows the entropy solution of the slope law, and its height decays by the law (\ref{eq:decay}) and forgets its initial value. If instead the small-scale physics is dispersive, the continuation can be different. I have not treated that case here. The zigzag rotating waves are exact solutions of the elastic model at any height, but a smooth wave does not approach them.

In summary, I have shown that the out-of-plane waves of a spinning relativistic elastic loop steepen under a cubic slope law, for any equation of state. The rate of steepening is proportional to $u^{2} - c_{L}^{2}$, and kinks form in a finite time. A reduced Lagrangian for rotating waves gives this law in closed form. It also recovers the linear spectrum found by Carter and Martin and gives the energy of the waves and their gravitational and electromagnetic power. The kinks radiate with the $-5/3$ spectrum of cosmic string kinks, cut off at a harmonic fixed by the speed of the wave. Each result agrees with direct numerical solutions for three equations of state. The same steepening occurs in the Newtonian loop of a Hookean string. I believe that its exact results and simple numerical checks make the spinning elastic loop an excellent system for further study of nonlinear waves on rotating relativistic strings, in flat space and around black holes.

\begin{acknowledgments}
The author used Claude Opus (Anthropic) to check algebra, to run the numerical codes, to assist with figures and to edit for clarity. The author reviewed and validated all AI-assisted output and takes full responsibility for the content of this article. The author declares no competing interests. This work received no external funding.
\end{acknowledgments}

\section*{Data availability}
The MATLAB code and the stored results that produce every number and figure in this article are openly available at \href{https://doi.org/10.5281/zenodo.24570573}{https://doi.org/10.5281/zenodo.24570573}.

\appendix

\section{Numerical method}\label{app:numerical-method}

I checked the algebra with the help of Claude Opus (Anthropic) and a computer algebra system, and ran the MATLAB codes with its help. I checked every formula in the paper against the numerical model described here. The string is represented by its position and velocity at $N$ equally spaced labels, with odd $N$ from 21 to 769. Derivatives in $\lambda$ are spectral. The equations of motion follow from the Lagrangian (\ref{eq:L}) as $\partial_{t} (\partial \mathcal{L}/\partial \mathbf{v}) + \partial_{\lambda} (\partial \mathcal{L}/\partial \mathbf{a}) = 0$. At each label they form a $3 \times 3$ linear system for the acceleration, whose matrix is the Hessian of $\mathcal{L}$ in $\mathbf{v}$. I compute the matrix with complex-step derivatives and solve the system by Cramer's rule. The time stepping is the classical fourth-order Runge--Kutta method, with 200 to 1000 steps per flap period. I followed a wave of height $0.05R$ at $u = 0.3$ for 20 flap periods, with 65 points and 200 steps per period. Its energy changed by $2 \times 10^{-12}$ of its value and its angular momentum by $2 \times 10^{-11}$. For Sec.~\ref{sec:decay-wave-kinks} the viscous acceleration described there is added to the acceleration. It is a regularization in the laboratory frame and is not covariant. For the tests on the relativistic Hookean string and on the Carter--Peter model, only the function $\rho(n)$ is replaced. The integrals $\mathcal{I}_{g}(u, j)$ of Sec.~\ref{sec:radiation-wave-kinks} are evaluated by adaptive quadrature for the odd harmonics up to $\ell = 2001$. For $w = 1$ the remainder of the sum is added from the power law.

Rotating waves are found by Newton's method on the condition that the equations of motion give the time derivative $W \hat{\mathbf{z}} \times \mathbf{X} + s \, \partial_{\lambda} \mathbf{X}$ for both positions and velocities. The height and $L_{z}$ are fixed, two phase conditions remove the freedom to turn and to relabel, and the search is restricted to the states with the symmetry of an $m$-lobe wave. No time integration is needed. The solver restricted to the fundamental harmonic of $z$, used in Fig.~\ref{fig:kappa}, converges to a residual of $10^{-15}$. Periodic orbits that combine frozen and turning parts were found by Levenberg--Marquardt shooting. For the radiation, the motion over one period is sampled at 64 times and interpolated spectrally to five times as many labels. The stress-energy per label is $\mathcal{T}^{00} = \mathbf{v} \cdot \partial\mathcal{L}/\partial\mathbf{v} - \mathcal{L}$, $\mathcal{T}^{i0} = \partial \mathcal{L}/\partial v^{i}$, $\mathcal{T}^{0i} = \mathcal{T}^{00} v^{i} + (\mathbf{v} \cdot \partial\mathcal{L}/\partial\mathbf{a}) a^{i}$ and $\mathcal{T}^{il} = v^{l} \partial\mathcal{L}/\partial v^{i} + a^{l} \partial\mathcal{L}/\partial a^{i}$. It is Fourier transformed in time and space on a grid of Gauss--Legendre polar angles and equally spaced azimuths. The tensor is symmetric to $10^{-16}$, and for a small turning wave it is conserved, $k_{\mu} T^{\mu\nu} = 0$, to $10^{-9}$. The slope law is solved with a second-order finite-volume scheme (minmod reconstruction and the local Lax--Friedrichs flux) on 4096 to 32\,768 cells, which reproduces an exact rarefaction to within $10^{-3}$. The viscous slope law (\ref{eq:visc}) is solved by a Fourier method with 512 to 4096 points.

\section{Coefficients of the weakly nonlinear theory}\label{app:coefficients-weakly-nonlinear}

Derivatives of $\mathcal{L}$ are evaluated at the ring with $V = w$, and subscripts denote partial derivatives. I expand $\int \mathcal{L} \, \mathrm{d}\lambda$ to fourth order in $z$, with the radial and azimuthal displacements $\delta r$ and $\delta\phi$ of second order. Because $\mathcal{L}_{\Pi} = 0$ on the turning wave, the terms in $\delta r'^{2}$ drop out. The in-plane fields then obey algebraic equations at each point, $\mathsf{H} (\delta r, \delta\phi')^{\mathrm{T}} = -\mathbf{f} \, (\Pi - \langle \Pi \rangle)$. Here $\mathsf{H}$ is the Hessian of $\mathcal{L}$ in $(r, \phi')$, $\mathbf{f} = (\mathcal{L}_{\Pi r}, \mathcal{L}_{\Pi\phi'})$ and $\langle \; \rangle$ is the average around the loop. Substituting the in-plane fields back leaves the density $\beta (\Pi - \langle \Pi \rangle)^{2}$, with $\beta = (\mathcal{L}_{\Pi\Pi} - \chi)/2$ and $\chi = \mathbf{f}^{\mathrm{T}} \mathsf{H}^{-1} \mathbf{f}$, and terms in $\langle \Pi \rangle$ that change the turning rate uniformly. A harmonic that turns at $w/R + \delta W$ contributes $\rho u \, \delta W \, \Pi$. Here $\rho u = \mathcal{L}_{\Pi W} - \mathcal{L}_{\Pi s}$ is the derivative of $\mathcal{L}_{\Pi}$ along $\delta s = -\delta W$, which keeps the rotation of the material fixed. Let the harmonic of $z$ with $j$ lobes have the complex amplitude $\hat{z}_{j}(t)$, for which $\delta W = -(\mathrm{d} \arg \hat{z}_{j}/\mathrm{d}t)/j$. The reduced Lagrangian is then a Lagrangian for the amplitudes. Its equations are $\mathrm{d}\hat{z}_{j}/\mathrm{d}t = (4\beta/\rho u) (q^{3})_{j}$, with $(q^{3})_{j}$ the $j$-th Fourier coefficient of $q^{3}$. The amplitude equations are equivalent to $\partial z/\partial t = (2\beta/\rho u) q^{3}$, up to a uniform drift. The derivative of this equation with respect to $\theta$ is Eq.~(\ref{eq:slope}). The equation of state enters $\mathsf{H}$, $\mathbf{f}$ and $\mathcal{L}_{\Pi\Pi}$ only through the first two derivatives of $\rho(n)$.

For the shift of the turning rate the average is $\langle \Pi \rangle = m^{2} A^{2}/2$. The unknowns are the uniform change of radius $\overline{\delta r}$ and the changes $\delta W$ and $\delta s$, per unit $\langle \Pi \rangle$. They solve the radial equation, the condition of fixed angular momentum and the fundamental harmonic of Eq.~(\ref{eq:zeq}),
\begin{equation}
\begin{pmatrix} \mathcal{L}_{rr} & \mathcal{L}_{rW} & \mathcal{L}_{rs} \\ \mathcal{L}_{rW} & \mathcal{L}_{WW} & \mathcal{L}_{Ws} \\ \mathcal{L}_{\Pi r} & \mathcal{L}_{\Pi W} & \mathcal{L}_{\Pi s} \end{pmatrix} \begin{pmatrix} \overline{\delta r} \\ \delta W \\ \delta s \end{pmatrix} = - \begin{pmatrix} \mathcal{L}_{\Pi r} \\ \mathcal{L}_{\Pi W} \\ (3 \mathcal{L}_{\Pi\Pi} - \chi)/2 \end{pmatrix} . \label{eq:kapsys}
\end{equation}
The right side of the last row collects the cubic term in $z$ and the $2m$-lobe in-plane response, which enters through $\chi$. Then $\kappa = (m^{2}/2) \, \delta W \, R^{3}/w$, which simplifies to Eq.~(\ref{eq:kappa}). The in-plane cubic (\ref{eq:cubic}) is the determinant of $\mathsf{H}$ with $2 j^{2} \mathcal{L}_{\Pi}$ added to its $rr$ element. The breathing frequency (\ref{eq:breath}) follows from $\mathcal{L}$ restricted to a uniform circle of varying radius.

\section{Radiation formulas}\label{app:radiation-formulas}

\subsection{The source}\label{app:source}

With the coordinates $(t, \lambda)$ on the worldsheet, the stress-energy of the string per unit label is
\begin{equation}
\mathcal{T}^{\mu\nu} = \sqrt{-h} \left[ (\rho + p) \frac{\dot{X}^{\mu} \dot{X}^{\nu}}{1 - |\mathbf{v}|^{2}} + p \, h^{\mu\nu} \right] , \label{eq:Tlabel}
\end{equation}
and the stress-energy tensor is $T^{\mu\nu}(t, \mathbf{x}) = \int \mathcal{T}^{\mu\nu} \, \delta^{3}(\mathbf{x} - \mathbf{X}(t, \lambda)) \, \mathrm{d}\lambda$. Here dots and primes denote $\partial_{t}$ and $\partial_{\lambda}$, and $h^{\mu\nu} = h^{AB} \partial_{A} X^{\mu} \partial_{B} X^{\nu}$ is the projector onto the worldsheet, with $h^{AB}$ the inverse of the induced metric. On the ring $h_{tt} = -(1 - u^{2})$, $h_{t\lambda} = uR$, $h_{\lambda\lambda} = R^{2}$, $\sqrt{-h} = R$ and $p = -\rho u^{2}$, which give
\begin{equation}
\mathcal{T}^{\mu\nu} = \rho R \left[ (1 + u^{2}) \dot{X}^{\mu} \dot{X}^{\nu} - \frac{u^{3}}{R} \left( \dot{X}^{\mu} X'^{\nu} + X'^{\mu} \dot{X}^{\nu} \right) - \frac{u^{2} (1 - u^{2})}{R^{2}} X'^{\mu} X'^{\nu} \right] . \label{eq:Tring}
\end{equation}
For the ring itself $\dot{X}^{\mu} = (1, u \hat{\boldsymbol{\phi}})$ and $X'^{\mu} = (0, R \hat{\boldsymbol{\phi}})$. Equation~(\ref{eq:Tring}) then gives the energy density $\rho (1 + u^{2})$, the momentum density $\rho u$ and no stress, per unit length, as stated in Sec.~\ref{sec:spinning-ring}. A displacement $z(t, \lambda)$ out of the plane changes the metric of the worldsheet only at second order. The values of $\rho$ and $p$ and the coefficients of Eq.~(\ref{eq:Tring}) are unchanged at first order. The turning wave is $z = A \cos m(\phi - w t/R)$ with $\phi = \lambda + ut/R$, for which $\dot{z} = -[(w - u)/R] z'$. With $\dot{X}^{z} = \dot{z}$ and $X'^{z} = z'$,
\begin{equation}
\delta \mathcal{T}^{0z} = \rho R \left[ (1 + u^{2}) \dot{z} - \frac{u^{3}}{R} z' \right] = -\rho u \, z' , \qquad \delta \mathcal{T}^{\phi z} = \rho R \left[ u \dot{z} - \frac{u^{2}}{R} z' \right] = -\rho u w \, z' . \label{eq:dT}
\end{equation}
The component $\delta \mathcal{T}^{zz}$ and the changes of the in-plane stresses are of second order.

\subsection{Gravitational power}\label{app:gravitational-power}

Let the part of a periodic source at the frequency $\omega$ be $T_{\omega}^{\mu\nu}(\mathbf{x}) \mathrm{e}^{-\mathrm{i} \omega t}$ plus its complex conjugate. Weinberg's result for the power radiated at that frequency is \cite{Weinberg72}
\begin{equation}
\frac{\mathrm{d}P}{\mathrm{d}\Omega} = \frac{G \omega^{2}}{\pi} \left[ T_{\omega}^{\mu\nu *}(\mathbf{k}) T_{\omega \, \mu\nu}(\mathbf{k}) - \frac{1}{2} \left| T_{\omega \; \mu}^{\mu}(\mathbf{k}) \right|^{2} \right] , \label{eq:weinberg}
\end{equation}
with $T_{\omega}(\mathbf{k})$ the spatial Fourier transform at $|\mathbf{k}| = \omega$. Because the source is conserved, the bracket equals the square of the transverse traceless part of the spatial stress. Take the direction $\hat{\mathbf{k}} = (\sin\Theta, 0, \cos\Theta)$, with the transverse unit vectors $\hat{\mathbf{e}}_{1} = (\cos\Theta, 0, -\sin\Theta)$ and $\hat{\mathbf{e}}_{2} = (0, 1, 0)$. With $T_{11}$, $T_{12}$ and $T_{22}$ the components of the transformed spatial stress along these vectors, the square is
\begin{equation}
\frac{1}{2} \left| T_{11} - T_{22} \right|^{2} + 2 \left| T_{12} \right|^{2} . \label{eq:TT}
\end{equation}
The part of the wave that varies as $\mathrm{e}^{-\mathrm{i}\omega t}$, with $\omega = m w/R$, is $(A/2) \mathrm{e}^{\mathrm{i} m \phi}$. At first order the spatial stress is $\delta \mathcal{T}^{\phi z}$, with one index along $\hat{\boldsymbol{\phi}} = (-\sin\phi, \cos\phi, 0)$ and the other along $z$. On the ring $\mathbf{k} \cdot \mathbf{X} = \sigma \cos\phi$, with $\sigma = \omega R \sin\Theta = m w \sin\Theta$, and the integrals around the ring are
\begin{equation}
\int_{0}^{2\pi} \mathrm{e}^{\mathrm{i} m \phi - \mathrm{i} \sigma \cos\phi} \left( 1, \; \cos\phi, \; \sin\phi \right) \mathrm{d}\phi = 2\pi (-\mathrm{i})^{m} \left( J_{m}(\sigma), \; \mathrm{i} J_{m}'(\sigma), \; -\frac{m}{\sigma} J_{m}(\sigma) \right) . \label{eq:bessel}
\end{equation}
Equations~(\ref{eq:dT}) and (\ref{eq:bessel}) make $T^{xz}$ and $T^{yz}$ proportional to $(m/\sigma) J_{m}(\sigma)$ and $\mathrm{i} J_{m}'(\sigma)$, with a common factor of modulus $\pi \rho u w \, m A$. Then $T_{11} = -2 \sin\Theta \cos\Theta \, T^{xz}$, $T_{22} = 0$ and $T_{12} = -\sin\Theta \, T^{yz}$. With $m \sin\Theta/\sigma = 1/w$, the expression (\ref{eq:TT}) becomes $2\pi^{2} \rho^{2} u^{2} m^{2} A^{2} [\cos^{2}\Theta \, J_{m}^{2} + w^{2} \sin^{2}\Theta \, J_{m}'^{2}]$, and Eq.~(\ref{eq:weinberg}) gives Eq.~(\ref{eq:dPg}). Integration over directions gives Eq.~(\ref{eq:Gg}). The full bracket of Eq.~(\ref{eq:weinberg}) also contains $\delta \mathcal{T}^{0z}$ and the displacement of the energy and momentum of the ring along $z$. The numerical evaluation of Sec.~\ref{sec:values-checks} uses the full bracket, and it agrees with the transverse traceless form to $10^{-8}$.

\subsection{Electromagnetic power}\label{app:electromagnetic-power}

The Maxwell counterpart of Eq.~(\ref{eq:weinberg}) is $\mathrm{d}P/\mathrm{d}\Omega = (\omega^{2}/2\pi) |\hat{\mathbf{k}} \times \mathbf{J}_{\omega}(\mathbf{k})|^{2}$ in Gaussian units, with $\mathbf{J}_{\omega}$ the part of the current density at the frequency $\omega$ \cite{Jackson99}. A conserved current on the worldsheet has the form $\mathcal{J}^{\mu} = \psi' \dot{X}^{\mu} - \dot{\psi} X'^{\mu}$ per unit label, for some potential $\psi(t, \lambda)$. On the ring $\psi = \Lambda_{0} \lambda - (I_{e} - \Lambda_{e} u) t$, with $\Lambda_{0}$ the charge per unit label, $\Lambda_{e} = \Lambda_{0}/R$ the charge per unit length in the laboratory and $I_{e}$ the current. The wave does not change $\psi$ at first order, and the first-order source is
\begin{equation}
\delta \mathcal{J}^{z} = \Lambda_{0} \dot{z} + (I_{e} - \Lambda_{e} u) z' = (I_{e} - \Lambda_{e} w) \, z' . \label{eq:dJ}
\end{equation}
The displacement $z$ also shifts the phase of the current $R I_{e} \hat{\boldsymbol{\phi}}$ of the ring, which adds the factor $-\mathrm{i} \omega z \cos\Theta$ at first order. With Eq.~(\ref{eq:bessel}) the components of $\mathbf{J}_{\omega}(\mathbf{k})$ along $\hat{\mathbf{e}}_{1}$ and $\hat{\mathbf{e}}_{2}$ have the magnitudes
\begin{equation}
|\hat{\mathbf{e}}_{1} \cdot \mathbf{J}_{\omega}| = \pi m A \, \frac{|I_{e} - \Lambda_{e} w \sin^{2}\Theta|}{\sin\Theta} \, |J_{m}(\sigma)| , \qquad |\hat{\mathbf{e}}_{2} \cdot \mathbf{J}_{\omega}| = \pi m A \, w \, |I_{e} \cos\Theta \, J_{m}'(\sigma)| , \label{eq:J12}
\end{equation}
and $|\hat{\mathbf{k}} \times \mathbf{J}_{\omega}|^{2}$ is the sum of their squares. Integration over directions gives Eq.~(\ref{eq:Pe}). Expanding the Bessel functions for small $\sigma$ gives the low-speed limits quoted in Sec.~\ref{sec:values-checks}.

\section{Similarity solution of the slope law}\label{app:similarity-solution-slope}

Inserting Eq.~(\ref{eq:sim}) into Eq.~(\ref{eq:slope}) with $\alpha < 0$ gives $g' (|\alpha| g^{2} - b) = g/2$ between shocks, whose solution is $\xi = |\alpha| g^{2} - 2 b \ln |g| + \mathrm{const}$. A shock that joins the slope $q_{-}$ on its left to $q_{+}$ on its right moves at $|\alpha| (q_{-}^{2} + q_{-} q_{+} + q_{+}^{2})/3$. The admissible shock of largest jump has this speed equal to the characteristic speed $|\alpha| q_{+}^{2}$ of its right state, which gives $q_{+} = -q_{-}/2$. In the similarity variables the shocks join $g_{0}$ to $-g_{0}/2$, and $b = |\alpha| g_{0}^{2}/4$. Between a shock and the next, $|g|$ runs from $g_{0}/2$ to $g_{0}$, and the width of this interval is half the period $2\pi/m$, which fixes $g_{0}$. The constant $C$ of Eq.~(\ref{eq:decay}) is the height of the fundamental harmonic of $z = \int q \, \mathrm{d}\theta$ for this profile, and it is the same for every $\alpha$, $m$ and initial height.

\end{document}